\documentclass[12pt,english,floatfix,superscriptaddress,aps,prd,preprint,showkeys,nofootinbib]{revtex4}
\usepackage{amsmath,amssymb,bm,mathtools}
\usepackage{graphicx}
\usepackage{booktabs}
\usepackage[colorlinks=true,citecolor=blue,linkcolor=blue,urlcolor=blue]{hyperref}
\usepackage{amsmath}
\usepackage{amssymb}
\usepackage{amsbsy}
\usepackage{amsfonts}
\usepackage{amsopn}
\usepackage{amstext}
\usepackage{graphicx}
\usepackage[english]{babel}
\usepackage{color}
\usepackage{slashed}
\usepackage{esint}
\usepackage[dvips]{epsfig}
\usepackage[dvips]{graphicx}
\usepackage{float}
\usepackage{units}
\usepackage{textcomp}
\usepackage{wasysym}
\usepackage{hyperref}
\usepackage{slashed}
\allowdisplaybreaks

\newcommand{\dd}{\mathrm d}
\newcommand{\ee}{\mathrm e}
\newcommand{\ii}{\mathrm i}
\newcommand{\Ms}{M_{\rm s}}

\newcommand{\kappaG}{\kappa}

\newcommand{\D}{\nabla}

\newcommand{\TT}{\mathrm{TT}}
\newcommand{\erf}{\operatorname{erf}}

\newcommand{\order}{\mathcal O}
\newcommand{\calG}{\mathcal G}

\newcommand{\hatk}{\hat{\bm k}}
\newcommand{\hatr}{\hat{\bm r}}

\definecolor{revisionpink}{rgb}{0.84,0.10,0.43}
\begin{document}

\title{A nonlocal extension of bumblebee gravity}

\author{F. M. Belchior}
\email{belchior@fisica.ufc.br}
\affiliation{Departamento de Física, Universidade Federal da Paraíba, Centro de Ciências Exatas e da Natureza, 58051-970, João Pessoa, Paraíba, Brazil}

\author{J. R. Nascimento}
\email{jroberto@fisica.ufpb.br}
\affiliation{Departamento de Física, Universidade Federal da Paraíba, Centro de Ciências Exatas e da Natureza, 58051-970, João Pessoa, Paraíba, Brazil}

\author{A. Yu. Petrov}
\email{petrov@fisica.ufpb.br}
\affiliation{Departamento de Física, Universidade Federal da Paraíba, Centro de Ciências Exatas e da Natureza, 58051-970, João Pessoa, Paraíba, Brazil}

 \author{P. J. Porfirio}
\email{pporfirio@fisica.ufpb.br}
\affiliation{Departamento de Física, Universidade Federal da Paraíba, Centro de Ciências Exatas e da Natureza, 58051-970, João Pessoa, Paraíba, Brazil}

\begin{abstract}
In this work, we construct a nonlocal extension of the bumblebee model, in which a v.e.v. of the bumblebee field breaks local Lorentz invariance spontaneously while the gravitational sector is softened by entire functions of the covariant d'Alembertian. We show that the mere dressing of the nonminimal operator, $B^\mu B^\nu\mathcal H(\Box)R_{\mu\nu}$, leaves the Lorentz-violating (LV) part of the graviton kinetic operator undressed for any $\mathcal H$, and we construct instead a matched completion, in which the local bumblebee action is evaluated on fields smeared by an entire function of the d'Alembertian fixed by the spin-2 form factor $a(\Box)$ of the nonlocal gravitational action, so that the complete tree-level Hessian of the metric--bumblebee system is the local one multiplied by $a$. The infrared limit of our theory is the usual bumblebee gravity model, it can be mapped to the minimal pure-gravity Standard Model Extension (SME) through
$\bar s^{\mu\nu}=\xi(b^\mu b^\nu-\eta^{\mu\nu}b^2/4)$, up to a renormalization of Newton's constant. Moreover, we derive the linearized metric and vector equations, showing that, around the broken Minkowski vacuum, the transverse-traceless inverse propagator factorizes as $a(-k^2)\,[k^2+\xi(b\cdot k)^2]$, so the entire function modifies off-shell exchange but creates no additional tree-level graviton pole. Finally, we separate Nambu-Goldstone and massive bumblebee modes, compute the tensor dispersion law for time- and space-like vacua, and obtain closed expressions for the Gaussian-smeared anisotropic Newtonian kernels.
\end{abstract}


\maketitle

\section{Introduction}

Recent results within studies of gravity, especially, the discovery of the cosmic acceleration \cite{SupernovaSearchTeam:1998fmf}, strongly increased the interest to modified gravity theories, which include various extensions of the usual Einstein gravity, such as higher-derivative gravity, gravity with additional fields, Lorentz-violating (LV) gravity, nonlocal gravity and many other approaches aimed, first, to explain accelerated expansion of the Universe, second, to provide a theory consistent at the quantum level (for a review of these extensions, see e.g. \cite{Petrov:2020wgy} and references therein).
In this paper we consider two of these ideas that are often studied separately. The first one is related to the use of weakly nonlocal, or infinite-derivative, operators in gravity (in most papers, see, e.g. \cite{Modesto:2017sdr},  these theories are simply referred to as nonlocal ones, while we refer to them as to weakly nonlocal ones to distinguish them from "strongly nonlocal" models based on integral operators, see e.g. \cite{Chicone:2011me} and references therein).  In a quadratic expansion around flat spacetime, the graviton propagator can be obtained by multiplication of the standard one by the inverse of an entire zero-free function, typically an exponential.  The ultraviolet behavior of quantum corrections is then improved without introducing the finite massive spin-2 ghost pole that appears in local curvature-squared gravity \cite{Stelle1977}.  This is the basic idea behind ghost-free infinite-derivative gravity and its super-renormalizable extensions \cite{Krasnikov1987,Tomboulis1997,BiswasMazumdarSiegel2006,BGKM2012,Modesto2012,BiswasConroyKoshelevMazumdar2014,ModestoRachwal2014,TalaganisBiswasMazumdar2015,BuoninfanteKoshelevMazumdar2018,CalcagniModestoNicolini2014,LiModestoRachwal2015,Kilicarslan2019}. The second idea is to introduce the spontaneous Lorentz symmetry violation (LSV) in gravity.  In bumblebee models, a vector field $B_\mu$ is driven by a potential to a nonzero vacuum value $b_\mu$, and the vacuum itself selects a preferred direction in spacetime \cite{KosteleckySamuel1989,Kostelecky2004,BluhmKostelecky2005,BluhmFungKostelecky2008}.  The simplest gravitational coupling transmitting this preferred direction to the metric is given by the term $\frac{\xi}{2\kappa}  \,B^\mu B^\nu R_{\mu\nu}$. At low energies, this coupling is the standard one for the pure-gravity sector of the Standard Model Extension (SME) \cite{BaileyKostelecky2006,KosteleckyRussell2011,KosteleckyMewes2016,Mewes2019}.  It has also generated a large literature on bumblebee black holes, stars, gravitational waves, and metric-affine extensions of such models \cite{BertolamiParamos2005,MalufAlmeidaCasanaFerreira2014,CasanaCavalcantePoulisSantos2018,MalufNeves2021,LiangXuLuShao2022,Amarilo2024,DelhomNascimentoOlmoPetrovPorfirio2020,LehumNascimentoPetrovPorfirio2024,BaileyMurrayWalterCardona2025,AlfaiaCarvalhoLehumNascimentoPetrovPorfirio2026,AraujoFilho2026}.

The purpose of this paper is to combine these two mechanisms in a way that is mathematically more careful than the naive prescription, which could suggest writing the local bumblebee action with a simple replacement of the Einstein-Hilbert sector by a nonlocal curvature-squared sector.  This certainly gives a sensible effective field theory at momenta much smaller than the nonlocal scale $\Ms$.  However, it does not automatically preserve the strongest feature of nonlocal gravity, that is, the absence of ghosts.  The pole statement in infinite-derivative gravity is multiplicative, where the kinetic operator is the Einstein kinetic operator multiplied by an entire function  (i.e., one with no poles).  If a two-derivative LV term is then added without the same dressing, the full denominator is no longer an entire factor times a local wave operator.  As we show below, this remains true even when the nonminimal operator itself is dressed, $B^\mu B^\nu\mathcal H(\Box)R_{\mu\nu}$: around a vacuum with constant $b_\mu$ the form factor acts on the total momentum of the graviton pair, which vanishes at quadratic order, and it drops out of the LV part of the kinetic operator.  A small-coupling expansion may still be useful, but the model should not be advertised as pole-safe  one in the same sense (within this context, we apply the methodology developed for studies of nonlocal LV scalar theories in Ref.~\cite{Carone2019}).

This point is important because, in the metric bumblebee model, the LV background can be studied with an enlarged set of spin projectors involving $b_\mu$, so that the local propagator has a nontrivial pole and residue structure \cite{MalufAlmeidaCasanaFerreira2014}.  In quadratic gravity, recent work has shown that LV bumblebee insertions feed into the one-loop counterterm structure \cite{LehumNascimentoPetrovPorfirio2024,AlfaiaCarvalhoLehumNascimentoPetrovPorfirio2026}.  Therefore, if one wants a genuinely nonlocal extension, the placement of the entire form factor is a part of the definition of the theory, not an afterthought. Our construction reduces to the usual bumblebee model in the infrared domain and evaluates its action on smeared fields, which are obtained from the metric and the bumblebee field by means of an entire function of the d'Alembertian fixed by the spin-2 form factor $a(\Box)$ of the gravitational sector; see Eqs.~\eqref{aFormFactor} and \eqref{smearedFields} (for related constructions of nonlocal theories from local ones see Ref.~\cite{ModestoCalcagni2021}).  In this matched completion the quadratic action around the broken Minkowski vacuum is the local one with $a(\Box)$ inserted, so that the transverse-traceless equation around the broken Minkowski vacuum takes the form $a(-k^2)\left[k^2+\xi(b\cdot k)^2\right]h_{\mu\nu}^{\TT}=0$  (we note that just the same dispersion relation as the one describing this equation, up to form factor, has been shown earlier to arise in local LV gravity in \cite{MalufAlmeidaCasanaFerreira2014}). We note also that since $a(-k^2)$ is assumed to be entire and zero-free, it cannot add a pole.  The bumblebee background changes the physical cone, while the nonlocal form factor changes the off-shell Green function.  This separation is the central organizing principle of the paper.

The paper is structured as follows.  Section \ref{s2} recalls the local bumblebee model and the SME map and introduces the nonlocal action, shows why a naive dressing of the nonminimal term fails, and defines the matched completion.  Section \ref{s3} derives the flat-background equations and the quadratic action, gives the pole-safe theorem and contrasts it with the naive dressing, and adds an explicit Lambert-function analysis showing why the naive dressing can acquire extra complex zeros.  Section \ref{sapp} is devoted to applications, namely, gravitational wave propagation, the sourced static metric and Ricci-flat solutions. We present our conclusions in Sec. \ref{s4}, and technical derivations are presented in the Appendices. 

\section{Theoretical model}\label{s2}

In this section, we will present the nonlocal bumblebee gravity.
Before introducing the nonlocal version, it is useful to briefly review the local one. It is worth highlighting that we will use the signature $(-,+,+,+)$ and $\kappaG=8\pi G$. Besides, the nonlocal scale is denoted by $\Ms$.  The local metric bumblebee action can be written as follows
\begin{align}
S_{\rm loc}=&\int \dd^4x\sqrt{-g}\left[\frac{1}{2\kappaG}\left(R+\xi B^\mu B^\nu R_{\mu\nu}\right)\right.\left.-\frac14 B_{\mu\nu}B^{\mu\nu}-V(X)+\mathcal L_{\rm m}\right],
\label{localAction}
\end{align}
with $B_{\mu\nu}=\D_\mu B_\nu-\D_\nu B_\mu$ and $X=B_\mu B^\mu \pm b^2$, with $b^2>0$. The potential is minimized at $X=0$.  A standard smooth choice for the potential such as $V=\lambda X^2/2$ leaves a massive radial mode.  A Lagrange multiplier choice, $V=\lambda X$, with $\lambda$ becoming a field, enforces the constraint $B_\mu B^\mu=\mp b^2$ exactly and removes the radial excitation at the level of the classical configuration space.  Both versions share the same low-energy preferred vacuum,  $g_{\mu\nu}=\eta_{\mu\nu}$, $B_\mu=b_\mu={\rm constant}$, and $b_\mu b^\mu=\mp b^2$, provided $V(0)=V'(0)=0$ for a smooth potential. In vacuum, the nonminimal coupling becomes
\begin{equation}
 S_\xi^{\rm IR}=\frac{\xi}{2\kappaG}\int\dd^4x\sqrt{-g}\,b^\mu b^\nu R_{\mu\nu} .
\end{equation}
From here on, to lighten the notation, $b^2$ denotes the signed norm $b_\mu b^\mu$ of the vacuum vector (equal to $\mp$ the positive constant entering $X$).  The Ricci tensor can be decomposed into trace and traceless pieces as follows
\begin{equation}
 R_{\mu\nu}=R^{\rm T}_{\mu\nu}+\frac14 g_{\mu\nu}R,
 \qquad R^{\rm T}_{\mu\nu}=R_{\mu\nu}-\frac14 g_{\mu\nu}R .
\end{equation}
Then, we have
\begin{equation}
 b^\mu b^\nu R_{\mu\nu}=\left(b^\mu b^\nu-\frac14 g^{\mu\nu}b^2\right)R^{\rm T}_{\mu\nu}+\frac14 b^2 R.
\label{traceTraceless}
\end{equation}
The trace term renormalizes the Einstein-Hilbert coefficient at this order, while the traceless piece is the part usually mapped to the minimal pure-gravity SME coefficient.  Around Minkowski spacetime, the induced coefficient reads
\begin{equation}
\bar s^{\mu\nu}=\xi\left(b^\mu b^\nu-\frac14\eta^{\mu\nu}b^2\right) .
\label{sbarMap}
\end{equation}
This equation will remain to describe the infrared map of the nonlocal model because all admissible nonlocal dressings are normalized to unity at zero momentum.
The local bumblebee theory also contains vector excitations. After writing $B_\mu=b_\mu+\beta_\mu$, one may decompose $\beta_{\mu}$ as follows
\begin{align}
& \beta_\mu=\beta^\perp_\mu+\frac{b_\mu}{b^2}\sigma,\\
& b^\mu\beta^\perp_\mu=0,
\label{betaDecomp}
\end{align}
with $\sigma=b\cdot\beta$. The transverse pieces are the Nambu-Goldstone directions of the broken local Lorentz transformations (see the discussion of the Nambu-Goldstone modes for the standard bumblebee gravity in \cite{BluhmKostelecky2005}), while $\sigma$ is the radial fluctuation.  For the smooth quadratic potential, the radial mass scale is of order $m_\sigma^2\sim \lambda b^2$ after canonical normalization; for a Lagrange multiplier, it is absent.  The massive mode of the coupled metric-vector system is obtained in Sec.~\ref{s3}, Eq.~\eqref{radialMode}.  This separation will be useful when we discuss the coupled spectrum.

The next step is to construct the nonlocal action for this theory. The parity-even weakly nonlocal gravitational action considered here is
\begin{align}
S_g=\frac{1}{2\kappaG}\int\dd^4x\sqrt{-g}\Big[&R+R\mathcal F_1(\Box)R
+R_{\mu\nu}\mathcal F_2(\Box)R^{\mu\nu}
+C_{\mu\nu\rho\sigma}\mathcal F_3(\Box)C^{\mu\nu\rho\sigma}\Big].
\label{gravAction}
\end{align}
The functions $\mathcal F_i(x)$ called the form factors are analytic at $x=0$ (see the discussion of form factors in nonlocal theories in \cite{BasiBeneito:2022wux}).  In four dimensions, the Weyl tensor form is convenient because it clearly identifies the spin-2 contribution, although one may trade it for Riemann-squared and Ricci-squared combinations up to the Gauss-Bonnet density and nonlocal commutator terms.
Two combinations of these functions are used throughout the paper.  For the normalization of Eq.~\eqref{gravAction}, we define the spin-2 form factor 
\begin{equation}
a(\Box)=1+\Box\mathcal F_2(\Box)+2\Box\mathcal F_3(\Box) ,
\label{aFormFactor}
\end{equation}
and the scalar form factor 
\begin{equation}
c(\Box)=1-4\Box\mathcal F_1(\Box)-\Box\mathcal F_2(\Box)+\frac23\Box\mathcal F_3(\Box) .
\label{cFormFactor}
\end{equation}
As shown in Sec.~\ref{s3}, they determine the spin-2 and spin-0 parts of the kinetic operator of the graviton, Eq.~\eqref{spinOperator}.  In this paper we focus on the case
\begin{equation}
a(\Box)=c(\Box)=\ee^{\gamma(\Box)},\qquad
6\mathcal F_1+3\mathcal F_2+2\mathcal F_3=0,
\label{acEqual}
\end{equation}
where $\gamma(z)$ is an entire function, with $\gamma(0)=0$ because $a(0)=1$; as recalled in Sec.~\ref{s3}, this choice removes the additional scalar pole of a generic curvature-squared model.  For an explicit example, we often use the simplest entire function
\begin{equation}
 a(\Box)=\exp\left(-\frac{\Box}{\Ms^2}\right),
\label{functionA}
\end{equation}
so that in Euclidean momentum space the propagator is exponentially suppressed.  More generally, all pole arguments below require only $ a(z)=\ee^{\gamma(z)}$, which implies that $a(z)$ has no zeros at finite complex $z$.

A first guess for the bumblebee sector is to dress each bilinear separately,
\begin{align}
S_B^{\rm naive}=&\int\dd^4x\sqrt{-g}\left[-\frac14B_{\mu\nu}\mathcal F_B(\Box)B^{\mu\nu}-V(X)\right]\nonumber\\
&+\frac{\xi}{4\kappaG}\int\dd^4x\sqrt{-g}\,\big[B^\mu B^\nu\mathcal H(\Box)R_{\mu\nu}+R_{\mu\nu}\mathcal H(\Box)(B^\mu B^\nu)\big],
\label{nonminimalAction}
\end{align}
with entire functions normalized to unity at zero argument, $\mathcal F_B(0)=\mathcal H(0)=1$, for instance
\begin{equation}
 \mathcal H(\Box)=\sum_{n=0}^{\infty}h_n\frac{\Box^n}{\Ms^{2n}},\qquad h_0=1 .
\label{Hseries}
\end{equation}
The symmetrized display of the nonminimal operator makes its bilinear structure manifest.  Since analytic functions of $\Box$ are formally self-adjoint (Appendix \ref{selfadjoint}), the two terms are equal, and writing $\mathcal H(\Box)=1+\{[\mathcal H(\Box)-1]/\Box\}\Box$, one finds the exact identity
\begin{align}
\frac{\xi}{2\kappaG}\int\dd^4x\sqrt{-g}\,R_{\mu\nu}\mathcal H(\Box)(B^\mu B^\nu)
=\frac{\xi}{2\kappaG}\int\dd^4x\sqrt{-g}\left[B^\mu B^\nu R_{\mu\nu}+R_{\mu\nu}\,\frac{\mathcal H(\Box)-1}{\Box}\,\Box(B^\mu B^\nu)\right],
\label{naiveIdentity}
\end{align}
where $[\mathcal H(\Box)-1]/\Box$ is again an entire function.  Hence the form factor acts only on gradients of the bilinear $B^\mu B^\nu$.  We consider a vacuum with constant $b_\mu$, write $g_{\mu\nu}=\eta_{\mu\nu}+h_{\mu\nu}$, and let a superscript $(n)$ denote the part of $n$-th order in the fluctuations.  The form factor cannot dress the term $b^\mu b^\nu R^{(2)}_{\mu\nu}$ that deforms the graviton cone, because $\Box^nR^{(2)}_{\mu\nu}$ contracted with constants is a total derivative: the form factor acts on the total momentum of the graviton pair, not on one leg.  As shown in Sec.~\ref{s3}, the tensor kinetic operator of the model \eqref{nonminimalAction} is, in momentum space, $a(-k^2)k^2+\xi(b\cdot k)^2$ for \emph{any} $\mathcal H$.  Equation \eqref{nonminimalAction} represents a legitimate infrared effective model and is useful for comparison with the literature, but it is not pole-safe.

We therefore define the nonlocal bumblebee sector differently.  Let
\begin{equation}
S_B^{\rm loc}[g,B]=\int\dd^4x\sqrt{-g}\left[\frac{\xi}{2\kappaG}B^\mu B^\nu R_{\mu\nu}-\frac14B_{\mu\nu}B^{\mu\nu}-V(X)\right]
\label{SBloc}
\end{equation}
be the bumblebee part of the local action \eqref{localAction}.  We introduce the vector
\begin{equation}
\mathcal Z_\mu\equiv\Box B_\mu-R_{\mu\nu}B^\nu=\D^\nu B_{\nu\mu}+\D_\mu\D_\nu B^\nu ,
\label{Zdef}
\end{equation}
and the smeared fields
\begin{equation}
\hat g_{\mu\nu}\equiv g_{\mu\nu}-2\,\mathcal S(\Box)R_{\mu\nu},\qquad
\hat B_\mu\equiv B_\mu+\mathcal S(\Box)\mathcal Z_\mu,\qquad
\mathcal S(\Box)\equiv\frac{\sqrt{a(\Box)}-1}{\Box},
\label{smearedFields}
\end{equation}
where $a(\Box)$ is the spin-2 form factor \eqref{aFormFactor}.  With Eq.~\eqref{acEqual}, $\sqrt a=\ee^{\gamma/2}$ and $\mathcal S$ are entire, and $\sqrt a$ is zero-free.  Since $\sqrt{a(0)}=1$, the apparent singularity of $\mathcal S(z)$ at $z=0$ is removable, with $\mathcal S(0)=a'(0)/2$.  The matched completion is the local bumblebee action evaluated on the smeared fields,
\begin{align}
S_B\equiv S_B^{\rm loc}[\hat g,\hat B]=\int\dd^4x\sqrt{-\hat g}\left[\frac{\xi}{2\kappaG}\hat B^\mu\hat B^\nu\hat R_{\mu\nu}-\frac14\hat B_{\mu\nu}\hat B^{\mu\nu}-V(\hat X)\right],
\label{bumblebeeAction}
\end{align}
where all hatted objects ($\hat g^{\mu\nu}$, $\hat R_{\mu\nu}$, $\hat B_{\mu\nu}=\partial_\mu\hat B_\nu-\partial_\nu\hat B_\mu$, $\hat X$, i.e.\ $X$ with $B_\mu B^\mu\to\hat g^{\mu\nu}\hat B_\mu\hat B_\nu$, and the raised indices of hatted tensors) are constructed from $\hat g_{\mu\nu}$ and $\hat B_\mu$ exactly as the unhatted ones are constructed from $g_{\mu\nu}$ and $B_\mu$; we assume that $\hat g_{\mu\nu}$ is nondegenerate, with this condition holds perturbatively.  Matter and the gravitational action \eqref{gravAction} remain functionals of $g_{\mu\nu}$, so that the map $(g,B)\to(\hat g,\hat B)$ is not a field redefinition of the full theory.  The role of the smearing is transparent at the linearized level: $-2R^{(1)}_{\mu\nu}$ and $\mathcal Z^{(1)}_\mu$ coincide with $\Box h_{\mu\nu}$ and $\Box\beta_\mu$ up to one and the same linearized diffeomorphism, so that the fluctuations of the smeared fields are $\sqrt{a(\Box)}\,(h_{\mu\nu},\beta_\mu)$ up to a diffeomorphism.  Since $S_B^{\rm loc}$ is diffeomorphism invariant, its quadratic part becomes the local one with $a(\Box)$ inserted, and when the gravitational sector satisfies $a=c$ [Eq.~\eqref{acEqual}], the complete quadratic action around the broken vacuum is the local one with $a(\Box)$ inserted (Appendix \ref{TTcurvature}).  Applied to the Einstein-Hilbert action, the same smearing reproduces at quadratic order the Ricci-only realization of Eq.~\eqref{gravAction} with $a=c$.  Nonlocal theories constructed from local ones, through the local equations of motion or through analytic nonlocal field redefinitions, were discussed in Ref.~\cite{ModestoCalcagni2021}.  For the Lagrange-multiplier potential $V=\lambda X$ the multiplier is smeared in the same way, $\hat\lambda=\sqrt{a(\Box)}\,\lambda$; its equation of motion then enforces $\hat X=0$.

Covariantly, integrations by parts do not commute freely with tensor indices in curved space; commutators generate curvature terms.  Those terms are of higher order in the flat-background expansion used for the spectrum, but they are a part of the nonlinear theory and must be retained in a background-field calculation.  The central distinction of the paper is between the naive dressing \eqref{nonminimalAction} and the matched completion \eqref{bumblebeeAction}, which we shall also call the pole-safe branch: in the latter the complete LV kinetic operator is multiplied by the same entire factor that controls the spin-2 propagator.

After having presented the action of our theory, let us obtain the field equations, which can be derived in a manner similar to that one used in \cite{LiModestoRachwal2015}. So, for every analytic form factor, we have
\begin{equation}
 \mathcal F(\Box)=\sum_{n=0}^{\infty} f_n \frac{\Box^n}{\Ms^{2n}},
\end{equation}
and, for a generic bilinear $A\mathcal F(\Box)B$,
\begin{align}
\delta\left[A\mathcal F(\Box)B\right]=\delta A\,\mathcal F(\Box)B+A\mathcal F(\Box)\delta B+\sum_{n=1}^{\infty}\frac{f_n}{\Ms^{2n}}\sum_{m=0}^{n-1}A\Box^m(\delta\Box)\Box^{n-m-1}B .
\label{deltaF}
\end{align}
The last line is the origin of the genuinely nonlocal stress-tensor terms. Around the flat space with constant $b_\mu$, it starts beyond the leading tensor propagator, but it is a part of the nonlinear theory and cannot be omitted in a background-field calculation.

For later use we record the contribution of the last line of Eq.~\eqref{deltaF} to the metric variation in closed form.  Let $P^{A}$ and $Q_{A}$ be two tensors of the same rank $r$, with $A=\alpha_1\cdots\alpha_r$, the first with contravariant and the second with covariant indices, and let $\delta\mathcal F$ denote the metric variation of the operator $\mathcal F(\Box)$ acting on the covariant tensor $Q_A$.  Up to total derivatives,
\begin{align}
P^{A}\,[\delta\mathcal F(\Box)]\,Q_{A}=\Theta_{\mu\nu}[P,Q;\mathcal F]\,\delta g^{\mu\nu},\qquad
\Theta_{\mu\nu}[P,Q;\mathcal F]\equiv\sum_{n=1}^{\infty}\frac{f_n}{\Ms^{2n}}\sum_{m=0}^{n-1}\vartheta_{\mu\nu}\!\left[\Box^mP,\Box^{n-m-1}Q\right],
\label{ThetaDef}
\end{align}
with
\begin{align}
\vartheta_{\mu\nu}[P,Q]=&-\D_{(\mu}P^{A}\,\D_{\nu)}Q_{A}+\frac12g_{\mu\nu}\left(\D_\lambda P^{A}\,\D^\lambda Q_{A}+P^{A}\,\Box Q_{A}\right)\nonumber\\
&+\frac12\D^\lambda\left(\mathcal J_{\lambda(\mu\nu)}+\mathcal J_{(\mu|\lambda|\nu)}-\mathcal J_{(\mu\nu)\lambda}\right),\nonumber\\
\mathcal J_{\lambda\alpha\beta}[P,Q]=&\sum_{i=1}^{r}\left[\left(\D_\lambda P_{\alpha}{}^{A_i}\right)Q_{\beta A_i}-P_{\alpha}{}^{A_i}\,\D_\lambda Q_{\beta A_i}\right],
\label{varthetaDef}
\end{align}
where in the $i$-th term the indices $\alpha$ and $\beta$ occupy the $i$-th slot of $P$ and of $Q$, and $A_i$ stands for the remaining $r-1$ contracted indices.  The first two terms of $\vartheta_{\mu\nu}$ come from the inverse metric and from the trace of the connection in $\Box$, and are the only ones for scalars; the last one comes from the connection acting on the tensor indices.

 It is convenient to introduce the following abbreviations
\begin{align}
 \Phi_1&\equiv \mathcal F_1(\Box)R,&\Phi^{(2)}_{\mu\nu}&\equiv \mathcal F_2(\Box)R_{\mu\nu}, \nonumber\\\Phi^{(3)}_{\mu\nu\rho\sigma}&\equiv
 \mathcal F_3(\Box)C_{\mu\nu\rho\sigma}.
\label{PhiDefinitions}
\end{align}
With the normalization of the action \eqref{gravAction}, the metric equation may be written as
\begin{equation}
 E_{\mu\nu}^{\rm IDG}+E_{\mu\nu}^{B}=\kappaG T_{\mu\nu}^{\rm m} .\label{fullMetricEOM}
\end{equation}
Here $E^{\rm IDG}_{\mu\nu}$ is the contribution of the gravitational action \eqref{gravAction} and $E^{B}_{\mu\nu}$ that of the bumblebee sector \eqref{bumblebeeAction}, displayed in Eq.~\eqref{EBexplicit} below.  The sign in Eq.~\eqref{fullMetricEOM} is fixed so that the local limit agrees with the standard bumblebee Einstein equation.  The infinite-derivative gravity contribution is
\begin{align}
E_{\mu\nu}^{\rm IDG}=&G_{\mu\nu}+E_{\mu\nu}^{(1)}+E_{\mu\nu}^{(2)}+E_{\mu\nu}^{(3)},
\label{EIDGsplit}
\end{align}
where
\begin{align}
E_{\mu\nu}^{(1)}=&2R_{\mu\nu}\Phi_1-\frac12g_{\mu\nu}R\Phi_1-2\D_\mu\D_\nu\Phi_1+2g_{\mu\nu}\Box\Phi_1+\mathcal Q_{\mu\nu}^{(1)},
\label{E1explicit}
\end{align}
\begin{align}
E_{\mu\nu}^{(2)}=&-\frac12g_{\mu\nu}R_{\alpha\beta}\Phi^{(2)\alpha\beta}
+R_{\mu}{}^{\alpha}\Phi^{(2)}_{\alpha\nu}+R_{\nu}{}^{\alpha}\Phi^{(2)}_{\alpha\mu}+\Box\Phi^{(2)}_{\mu\nu}\nonumber\\&+g_{\mu\nu}\D_\alpha\D_\beta\Phi^{(2)\alpha\beta}-\D_\alpha\D_\mu\Phi^{(2)\alpha}{}_{\nu}-\D_\alpha\D_\nu\Phi^{(2)\alpha}{}_{\mu}+\mathcal Q_{\mu\nu}^{(2)},
\label{E2explicit}
\end{align}
and
\begin{align}
E_{\mu\nu}^{(3)}=&-\frac12g_{\mu\nu}C_{\alpha\beta\rho\sigma}
\Phi^{(3)\alpha\beta\rho\sigma}+2C_{\mu\alpha\beta\gamma}\Phi_{\nu}^{(3)\alpha\beta\gamma}\nonumber\\&
+4\D^\alpha\D^\beta\Phi^{(3)}_{\mu\alpha\nu\beta}
+2R^{\alpha\beta}\Phi^{(3)}_{\mu\alpha\nu\beta}+\mathcal Q_{\mu\nu}^{(3)}.
\label{E3explicit}
\end{align}
Here, in Eq.~\eqref{E3explicit} symmetrization in $\mu\nu$ is understood.  The tensors $\mathcal Q^{(i)}_{\mu\nu}$ are the explicit $\delta\Box$ pieces.  For the scalar curvature term one may display them in the compact standard form
\begin{align}
\mathcal Q_{\mu\nu}^{(1)}=&-\Omega_{\mu\nu}^{(1)}+\frac12 g_{\mu\nu}\left(\Omega^{(1)\alpha}{}_{\alpha}+\bar\Omega^{(1)}\right),\label{eq:Q1explicit}\\
\Omega_{\mu\nu}^{(1)}=&\sum_{n=1}^{\infty}\frac{f_{1n}}{\Ms^{2n}}
\sum_{m=0}^{n-1}\D_\mu\Box^mR\,\D_\nu\Box^{n-m-1}R,
\nonumber\\\bar\Omega^{(1)}=&\sum_{n=1}^{\infty}\frac{f_{1n}}{\Ms^{2n}}\sum_{m=0}^{n-1}\Box^mR\,\Box^{n-m}R .
\nonumber
\end{align}
Here $f_{1n}$ are the Taylor coefficients of $\mathcal F_1$, $\mathcal F_1(\Box)=\sum\limits_{n\geq0}f_{1n}\Box^n/\Ms^{2n}$.  For the Ricci and Weyl sectors one must also include the connection-index variations generated when $\Box$ acts on tensors.  They are contained in the general formula \eqref{ThetaDef}:
\begin{equation}
\mathcal Q^{(1)}_{\mu\nu}=\Theta_{\mu\nu}[R,R;\mathcal F_1],\qquad
\mathcal Q^{(2)}_{\mu\nu}=\Theta_{\mu\nu}[R^{\alpha\beta},R_{\alpha\beta};\mathcal F_2],\qquad
\mathcal Q^{(3)}_{\mu\nu}=\Theta_{\mu\nu}[C^{\alpha\beta\rho\sigma},C_{\alpha\beta\rho\sigma};\mathcal F_3],
\label{Q23definition}
\end{equation}
the first of which reproduces Eq.~\eqref{eq:Q1explicit}.  The $\delta\Box$ terms of infinite-derivative gravity were first worked out in Ref.~\cite{BiswasConroyKoshelevMazumdar2014}.  For constant $\mathcal F_i$, the $\mathcal Q^{(i)}_{\mu\nu}$ vanish and the local curvature-squared equations are recovered.  The bumblebee contribution $E^{B}_{\mu\nu}$ is constructed from the tensors that appear in the local field equations, $G_{\mu\nu}+\mathcal E^{B}_{\mu\nu}=\kappaG T^{\rm m}_{\mu\nu}$ and $\mathcal V^{\mu}=0$, namely
\begin{align}
\mathcal E^{B}_{\mu\nu}\equiv-\kappaG T^{B}_{\mu\nu}-\xi X_{\mu\nu},\qquad
\mathcal V^{\mu}\equiv\D_\nu B^{\nu\mu}-2V'(X)B^\mu+\frac{\xi}{\kappaG}B_\nu R^{\nu\mu},
\label{localEOMtensors}
\end{align}
with
\begin{align}
T_{\mu\nu}^{B}=&B_{\mu\alpha}B_{\nu}{}^{\alpha}-\frac14g_{\mu\nu}B_{\alpha\beta}B^{\alpha\beta}-g_{\mu\nu}V(X)+2V'(X)B_\mu B_\nu ,
\label{TBexplicit}
\end{align}
the standard bumblebee Maxwell stress tensor plus the potential contribution, and
\begin{align}
X_{\mu\nu}=&\frac12g_{\mu\nu}B^\alpha B^\beta R_{\alpha\beta}
-B_\mu B^\alpha R_{\alpha\nu}-B_\nu B^\alpha R_{\alpha\mu}
\nonumber\\&+\frac12\D_\alpha\D_\mu(B^\alpha B_\nu)
+\frac12\D_\alpha\D_\nu(B^\alpha B_\mu)
\nonumber\\&-\frac12\Box(B_\mu B_\nu)-\frac12g_{\mu\nu}\D_\alpha\D_\beta(B^\alpha B^\beta),
\label{ElocXi}
\end{align}
which is the ordinary metric-bumblebee result arising due to the non-minimal coupling \cite{CasanaCavalcantePoulisSantos2018}.  Both $\mathcal E^B_{\mu\nu}$ and $\mathcal V^\mu$ vanish on the LV Minkowski vacuum, where $B_{\mu\nu}=0$ and $V(0)=V'(0)=0$.  Let $\hat{\mathcal E}^{B}_{\mu\nu}\equiv\mathcal E^{B}_{\mu\nu}[\hat g,\hat B]$ and $\hat{\mathcal V}^{\mu}\equiv\mathcal V^{\mu}[\hat g,\hat B]$ denote the same tensors constructed from the smeared fields \eqref{smearedFields}, and we define
\begin{equation}
\mathfrak E^{\mu\nu}\equiv\sqrt{\frac{\hat g}{g}}\;\hat g^{\mu\alpha}\hat g^{\nu\beta}\hat{\mathcal E}^{B}_{\alpha\beta},\qquad
\mathfrak V^{\mu}\equiv\sqrt{\frac{\hat g}{g}}\;\hat{\mathcal V}^{\mu} ;
\label{frakDefs}
\end{equation}
the indices of $\mathfrak E$, $\mathfrak V$ and of all unhatted objects are moved with $g_{\mu\nu}$.  Varying Eq.~\eqref{bumblebeeAction} by the chain rule, and using Eq.~\eqref{ThetaDef} for the variation of the operator $\mathcal S(\Box)$, one finds the bumblebee contribution to Eq.~\eqref{fullMetricEOM},
\begin{align}
E^{B}_{\mu\nu}=\mathfrak E_{\mu\nu}+2\,\mathcal P_{\mu\nu}\!\left[\mathcal S(\Box)\mathfrak E\right]+2\kappaG\,\mathcal Z^{\dagger}_{\mu\nu}\!\left[\mathcal S(\Box)\mathfrak V\right]
+2\,\Theta_{\mu\nu}[\mathfrak E,R;\mathcal S]+2\kappaG\,\Theta_{\mu\nu}[\mathfrak V,\mathcal Z;\mathcal S],
\label{EBexplicit}
\end{align}
where, for a symmetric tensor $Y_{\mu\nu}$ and a vector $U^\mu$,
\begin{align}
\mathcal P_{\mu\nu}[Y]\equiv&-\D_\alpha\D_{(\mu}Y_{\nu)}{}^{\alpha}+\frac12\Box Y_{\mu\nu}+\frac12g_{\mu\nu}\D_\alpha\D_\beta Y^{\alpha\beta},\nonumber\\
\mathcal Z^{\dagger}_{\mu\nu}[U]\equiv&\,\vartheta_{\mu\nu}[U,B]-\mathcal P_{\mu\nu}\!\left[U_{(\alpha}B_{\beta)}\right]-U^\alpha R_{\alpha(\mu}B_{\nu)} .
\label{PZdefs}
\end{align}
The first term of Eq.~\eqref{EBexplicit} comes from the explicit dependence of $\hat g_{\mu\nu}$ on $g_{\mu\nu}$, the second and the third from the metric dependence of $R_{\mu\nu}$ and of $\mathcal Z_\mu$ in Eq.~\eqref{smearedFields} ($\mathcal P_{\mu\nu}$ and $\mathcal Z^\dagger_{\mu\nu}$ are the adjoints of their linearizations), and the last two from the metric dependence of the operator $\mathcal S(\Box)$, with $\mathfrak E^{\alpha\beta}$, $R_{\alpha\beta}$ and $\mathfrak V^\alpha$, $\mathcal Z_\alpha$ as the two arguments of Eq.~\eqref{ThetaDef}.  The vector equation reads
\begin{align}
\mathfrak V^{\nu}+\Box\!\left[\mathcal S(\Box)\mathfrak V^{\nu}\right]-R^{\nu}{}_{\mu}\,\mathcal S(\Box)\mathfrak V^{\mu}=0 .
\label{fullVectorEOM}
\end{align}
In the local limit $\mathcal S\to0$ one has $E^B_{\mu\nu}\to\mathcal E^B_{\mu\nu}$ and Eq.~\eqref{fullVectorEOM} becomes the standard equation $\D_\mu B^{\mu\nu}=2V'(X)B^\nu-(\xi/\kappaG)B_\mu R^{\mu\nu}$.  Two properties of these equations are used below.  (i) If $R_{\mu\nu}=0$ and $\mathcal Z_\mu=0$, then $\hat g_{\mu\nu}=g_{\mu\nu}$ and $\hat B_\mu=B_\mu$, so that $\mathfrak E_{\mu\nu}=\mathcal E^B_{\mu\nu}$ and $\mathfrak V^\mu=\mathcal V^\mu$; therefore
\begin{equation}
R_{\mu\nu}=0,\quad \mathcal Z_\mu=0,\quad \mathcal E^B_{\mu\nu}=0,\quad \mathcal V^\mu=0
\qquad\Longrightarrow\qquad E^{B}_{\mu\nu}=0,\quad \mathfrak V^{\mu}=0 ,
\label{NUvanish}
\end{equation}
i.e.\ the bumblebee sector then drops out of Eq.~\eqref{fullMetricEOM} and Eq.~\eqref{fullVectorEOM} is satisfied.  (ii) Around the LV Minkowski vacuum, $E^B_{\mu\nu}$ and the left-hand side of Eq.~\eqref{fullVectorEOM} linearize to $a(\Box)\,\mathcal E^{B(1)}_{\mu\nu}$ and $a(\Box)\,\mathcal V^{(1)\nu}$, respectively (Appendix \ref{TTcurvature}).  Diffeomorphism invariance relates the divergence of Eq.~\eqref{fullMetricEOM} to Eq.~\eqref{fullVectorEOM}, providing a useful check on any explicit expansion. We now restrict ourselves by tree-level fluctuations around the LV Minkowski vacuum, where the pole and Green function statements can be made sharply.

\section{Linearization around the LV Minkowski vacuum}\label{s3}

In this section, we will analyze the linearized version of our theory. Initially, we consider the following fluctuations 
\begin{align}
 &g_{\mu\nu}=\eta_{\mu\nu}+h_{\mu\nu},\\ & B_\mu=b_\mu+\beta_\mu,
\label{fluctuations}
\end{align}
with constant $b_\mu$. Thus, up to first order, we have
\begin{align}
R_{\mu\nu}^{(1)}=&\frac12\left(\partial_\rho\partial_\mu h^\rho{}_{\nu}+\partial_\rho\partial_\nu h^\rho{}_{\mu}
-\Box h_{\mu\nu}-\partial_\mu\partial_\nu h\right),
\label{linearRicci}\\
R^{(1)}=&\partial_\mu\partial_\nu h^{\mu\nu}-\Box h,
\label{linearScalar}\\
G_{\mu\nu}^{(1)}=&R_{\mu\nu}^{(1)}-\frac12\eta_{\mu\nu}R^{(1)} .
\label{linearEinstein}
\end{align}
Here $h\equiv\eta^{\mu\nu}h_{\mu\nu}$, and the indices of the fluctuations are raised with $\eta^{\mu\nu}$.  The fluctuation of the norm is
\begin{equation}
 \delta X^{(1)}=2b\cdot\beta-h_{\mu\nu}b^\mu b^\nu .
\label{deltaXlinear}
\end{equation}
Using property (ii) of Sec.~\ref{s2}, the linearized vector equation is
\begin{align}
a(\Box)\left[\partial_\mu\left(\partial^\mu\beta^\nu-\partial^\nu\beta^\mu\right)-2V''(0)\,\delta X^{(1)}b^\nu+\frac{\xi}{\kappaG}b_\mu R^{(1)\mu\nu}\right]=0,
\label{linearVector}
\end{align}
so the gauge-invariant radial fluctuation is not simply $b\cdot\beta$ once gravity is dynamical.  For $a=c$, the Lorentz-invariant metric operator is $a(\Box)G^{(1)}_{\mu\nu}$.  Denoting by $\mathcal C^{(1)}_{\mu\nu}[h,\beta;b]$ the linearization of the local tensor $X_{\mu\nu}$ in Eq.~\eqref{ElocXi}, the coupled metric equation takes the form
\begin{align}
a(\Box)\left[G^{(1)}_{\mu\nu}-2\kappaG V''(0)\,\delta X^{(1)}b_\mu b_\nu-\xi\,\mathcal C^{(1)}_{\mu\nu}[h,\beta;b]\right]=\kappaG T^{\rm m}_{\mu\nu} .
\label{linearMetric}
\end{align}
Thus the linearized equations of the matched completion are the local bumblebee equations acted on by the single operator $a(\Box)$.  In the Lagrange multiplier theory $2V''(0)\delta X^{(1)}$ is replaced by $2\Lambda$, where $\Lambda$ is the fluctuation of the multiplier $\lambda$, and the equations are supplemented by the constraint $\delta X^{(1)}=0$.  Explicitly,
\begin{align}
\mathcal C^{(1)}_{\mu\nu}={}&\frac12\eta_{\mu\nu}b^\alpha b^\beta R^{(1)}_{\alpha\beta}
-b_\mu b^\alpha R^{(1)}_{\alpha\nu}-b_\nu b^\alpha R^{(1)}_{\alpha\mu}\nonumber\\
&+\frac12\left[\nabla_\alpha\nabla_\mu(B^\alpha B_\nu)
+\nabla_\alpha\nabla_\nu(B^\alpha B_\mu)-\Box(B_\mu B_\nu)-\eta_{\mu\nu}\nabla_\alpha\nabla_\beta(B^\alpha B^\beta)\right]^{(1)} .
\label{Clinear}
\end{align}
The superscript $(1)$ above instructs one to retain both the fluctuations of the bilinears and the linearized connections. This compact notation prevents the omission of connection terms.  Equations \eqref{linearVector} and \eqref{linearMetric} are the coupled sourced system used below.  At intermediate steps, we will use de Donder gauge given by
\begin{equation}
 \partial^\mu h_{\mu\nu}=\frac12\partial_\nu h.
\label{dedonder}
\end{equation}
We later project onto transverse-traceless modes, which are only physical relevant ones.  The Lorentz-invariant nonlocal sector gives the usual spin-projector inverse operator \cite{VanNieuwenhuizen1973}
\begin{equation}
\mathcal O_g(k)=k^2\left[a(-k^2)P^{(2)}+\left[a(-k^2)-3c(-k^2)\right]P_s^{(0)}\right]+\hbox{gauge pieces},
\label{spinOperator}
\end{equation}
where $a$ and $c$ are the spin-2 and scalar form factors defined in Eqs.~\eqref{aFormFactor} and \eqref{cFormFactor}.  The Weyl term contributes $2\Box\mathcal F_3$ to both $a$ and $3c$, so it cancels from the spin-0 coefficient $a-3c=-2+4\Box(3\mathcal F_1+\mathcal F_2)$.  A minimal Einstein-like spectrum is obtained for the condition \eqref{acEqual}, which removes the additional scalar pole of a generic curvature-squared model \cite{BiswasConroyKoshelevMazumdar2014}.  The local nonminimal term contributes to the quadratic action
\begin{align}
S_\xi^{(2)}=&\frac{\xi}{2\kappaG}\int\dd^4x\,b^\mu b^\nu R_{\mu\nu}^{(2)}(h)+\frac{\xi}{\kappaG}\int\dd^4x\,b^{(\mu}\beta^{\nu)}R_{\mu\nu}^{(1)}(h)
+S_{\xi,hb}^{(2)} .
\label{SxiQuadraticStructure}
\end{align}
The first term is the direct metric deformation, the second is metric-vector mixing, and $S_{\xi,hb}^{(2)}$ contains the variations of $\sqrt{-g}$ and of the raised vector indices.  These pieces must be combined before projecting; discarding them separately gives a gauge-dependent result.  In the constrained sector $\delta X^{(1)}=0$, with no independent homogeneous vector wave, the local equations admit, for $b\cdot k\neq0$, two tensor eigenmodes: the transverse-traceless modes with $b^\mu h_{\mu\nu}=0$, which decouple from $\beta_\mu$ (the case $b\cdot k=0$ is treated in Sec.~\ref{waves}).  For a plane wave $h_{\mu\nu}=\epsilon_{\mu\nu}\exp(\ii k\cdot x)$ these modes obey the characteristic equation $k^2+\xi(b\cdot k)^2=0$ known to arise in the local bumblebee models \cite{MalufAlmeidaCasanaFerreira2014,Amarilo2024}.  Appendix \ref{TTcurvature} shows that in the matched completion the common form factor multiplies the complete Hessian of the coupled metric-vector system rather than only one term.  This is the precise sense in which the matched completion is pole-safe.

The bumblebee propagator is subtle because the kinetic term is Maxwell-like although the theory need not possess an internal $U(1)$ gauge symmetry.  The potential selects a vacuum direction and either constrains the radial fluctuation or gives it finite stiffness.  We first display the free vector Green function before restoring metric--vector mixing.

The vector quadratic action, before mixing with the metric, is
\begin{equation}
 S_{B,0}^{(2)}=\int\dd^4x\left[-\frac14\beta_{\mu\nu}a(\Box)\beta^{\mu\nu}-\frac12 \zeta\sigma_g a(\Box)\sigma_g\right],
\label{vectorQuadratic}
\end{equation}
where $\sigma_g\equiv b\cdot\beta-\frac12 b^\mu b^\nu h_{\mu\nu}=\delta X^{(1)}/2$ and $\zeta=4V''(0)$ is dimensionless.  It is a stiffness parameter, not by itself a physical mass squared.  In the Lagrange multiplier theory, one imposes $\sigma_g=0$ before inverting the remaining operator.  After setting $h_{\mu\nu}=0$ temporarily and defining $q(k^2)\equiv a(-k^2)$,
the quadratic kernel in momentum space may be written, up to the overall sign fixed by the Fourier convention, as follows
\begin{equation}
 \mathcal K_{\mu\nu}^{B}(k)=q(k^2)\left[k^2\eta_{\mu\nu}-k_\mu k_\nu+\zeta b_\mu b_\nu\right] .
\label{eq:bumblebeeKernel}
\end{equation}
The corresponding Green function, defined by
$\mathcal K_{\mu\alpha}^{B}\mathcal G_B^{\alpha}{}_{\nu}=\eta_{\mu\nu}$ away from the axial surface $b\cdot k=0$, is
\begin{align}
\mathcal G_{\mu\nu}^{B}(k)=&\frac{1}{q(k^2)k^2}\left[\eta_{\mu\nu}-\frac{k_\mu b_\nu+k_\nu b_\mu}{b\cdot k}+\frac{b^2 k_\mu k_\nu}{(b\cdot k)^2}\right]{+\frac{k_\mu k_\nu}{q(k^2)\,\zeta(b\cdot k)^2}} .
\label{bumblebeeGreenSmooth}
\end{align}
With the Feynman prescription appropriate to the signature $(-,+,+,+)$, $k^2\to k^2-i0$, the propagator is $-i\,\mathcal G_{\mu\nu}^{B}$.  The first term has the familiar axial-projector structure and is multiplied by the inverse nonlocal form factor.  The last term represents the finite-stiffness sector, and it is absent after the multiplier constraint is imposed.  The constrained propagator is
\begin{align}
D_{\mu\nu}^{B}(k)=&-\frac{i}{a(-k^2)}\frac{\Pi_{\mu\nu}^{(b)}(k)}{k^2-i0},\label{bumblebeePropagator}\\\Pi_{\mu\nu}^{(b)}(k)=&\eta_{\mu\nu}-\frac{k_\mu b_\nu+k_\nu b_\mu}{b\cdot k}+\frac{b^2 k_\mu k_\nu}{(b\cdot k)^2}.\label{bumblebeeAxialProjector}
\end{align}
It satisfies $b^\mu D_{\mu\nu}^{B}=0$.  Off shell,
\begin{equation}
k^\mu\Pi^{(b)}_{\mu\nu}=k^2\left[-\frac{b_\nu}{b\cdot k}
+\frac{b^2k_\nu}{(b\cdot k)^2}\right],
\label{kPiIdentity}
\end{equation}
so $k$-transversality holds on the massless shell, not for generic $k^2\neq0$.  The pole at $k^2=0$ is the Maxwell-like Nambu-Goldstone pole of the vector at fixed metric; the mixing with the metric displaces it, see Eq.~\eqref{vectorCone} below.  The factors $(b\cdot k)^{-1}$ and $(b\cdot k)^{-2}$ are axial-projector singularities rather than particle poles; a prescription is required if loop integrations cross $b\cdot k=0$ (the corresponding loop integrations can be performed with use of the methodology described in \cite{Leibbrandt:1987qv}.  Since $a(z)=\exp[\gamma(z)]$ with $\gamma$ entire, no additional zeros are introduced in the transverse denominator.  For $a(-k^2)=\exp(k^2/\Ms^2)$ the Euclidean propagator is exponentially damped.  The finite-stiffness term in Eq.~\eqref{bumblebeeGreenSmooth} has no ordinary $k^2=m^2$ poles, confirming that it should not be described as a conventional massive particle without a separate constraint analysis.  A massive pole does appear once the mixing with the metric is included, see Eq.~\eqref{radialMode}.

It is useful to emphasize the physical meaning of this propagator.  The transverse excitations resemble photons because the antisymmetric kinetic term propagates two massless modes after the length constraint removes the component along $b_\mu$.  They are nevertheless not photons by assumption: the underlying vector field need not possess an exact internal $U(1)$ gauge symmetry.  The axial form of \eqref{bumblebeePropagator} is a consequence of the vacuum constraint and of the Maxwell kinetic operator, not a gauge choice imposed on an ordinary gauge field.

The metric and the vector mix in two ways.  First, the norm term of Eq.~\eqref{vectorQuadratic} depends on $\sigma_g=b\cdot\beta-\frac12h_{bb}$, with $h_{bb}\equiv b^\mu b^\nu h_{\mu\nu}$, so that it couples $b\cdot\beta$ to $h_{bb}$ already at zeroth order in $\xi$ (in the multiplier theory this is the constraint $2b\cdot\beta=h_{bb}$).  This mixing is removed by the shift
\begin{equation}
\beta_\mu=\beta'_\mu+\partial_\mu\varphi,\qquad (b\cdot\partial)\varphi=\frac12h_{bb},
\label{betaShift}
\end{equation}
which leaves $\beta_{\mu\nu}$ unchanged and gives $\sigma_g=b\cdot\beta'$.  The gradient $\partial_\mu\varphi$ is the response of the vector that keeps its norm at the minimum of the potential when the metric is perturbed.  It has no field strength; it is nonlocal along $b_\mu$ [in momentum space $\partial_\mu\varphi\to k_\mu h_{bb}/(2\,b\cdot k)$], and it is present whenever $h_{bb}\neq0$, also when the source does not couple to the vector.  Second, the curvature coupling gives
\begin{align}
 S_{\rm mix}^{(2)}=&\frac{\xi}{\kappaG}\int\dd^4x\,
 b^{\mu}\beta^{\nu}a(\Box)R_{\mu\nu}^{(1)}(h)\nonumber\\
 =&\frac{\xi}{\kappaG}\int\dd^4x\,b^{\mu}\beta^{\prime\nu}a(\Box)R_{\mu\nu}^{(1)}(h)+\frac{\xi}{4\kappaG}\int\dd^4x\,h_{bb}\,a(\Box)R^{(1)}(h),
\label{mixingTerm}
\end{align}
where the last term follows from the contracted Bianchi identity $\partial^\nu R^{(1)}_{\mu\nu}=\frac12\partial_\mu R^{(1)}$ and is a metric--metric contribution of first order in $\xi$.  At the quadratic order the coupled propagator of the variables $(h_{\mu\nu},\beta'_\mu)$ follows from the block kernel
\begin{equation}
\mathcal K_{\rm full}=a(-k^2)
\begin{pmatrix}
\mathcal K_h^{(0)}+\xi\mathcal K_h^{(1)} & \xi\mathcal M\\
\xi\mathcal M^{\rm T} & \mathcal K_B
\end{pmatrix} .
\end{equation}
Here $\mathcal K_h^{(1)}$ collects the terms of Eq.~\eqref{SxiQuadraticStructure} that are quadratic in $h_{\mu\nu}$ and the last term of Eq.~\eqref{mixingTerm}, while $\mathcal M$ and $\mathcal K_B$ refer to $\beta'_\mu$. Using the representation $\mathcal K_h=\mathcal K_h^{(0)}+\xi\mathcal K_h^{(1)}$, we find that the inverse matrix contains both the correction of the first order in $\xi$ and the mixed correction,
\begin{align}
\mathcal D_{hh}={}&(\mathcal K_h^{(0)})^{-1}
-\xi(\mathcal K_h^{(0)})^{-1}\mathcal K_h^{(1)}(\mathcal K_h^{(0)})^{-1}
+\order(\xi^2),\nonumber\\
\mathcal D_{hB}=&-\xi(\mathcal K_h^{(0)})^{-1}\mathcal M\mathcal K_B^{-1}
+\order(\xi^2),\nonumber\\
\mathcal D_{BB}=&\mathcal K_B^{-1}+\order(\xi^2).
\label{blockPropagator}
\end{align}
Here the blocks are those of the local theory, and the propagators of the nonlocal theory are the blocks of Eq.~\eqref{blockPropagator} divided by $a(-k^2)$.  This formula makes the ordering used in the tensor-pole analysis explicit.  The direct $b^\mu b^\nu R_{\mu\nu}$ insertion shifts the graviton cone at order $\xi b^2$, whereas integrating out the vector fluctuation $\beta'_\mu$ produces
\begin{equation}
 \Delta\mathcal K_h^{(\beta)} =-\xi^2\mathcal M\mathcal K_B^{-1}\mathcal M^{\rm T},
\label{metricCorrectionFromBeta}
\end{equation}
which starts at order $\xi^2$.  Restoring the normalizations ($\mathcal K_h\sim k^2/\kappaG$, $\mathcal M\sim b\,k^2/\kappaG$, $\mathcal K_B\sim k^2$), its size relative to the direct term is $\xi/\kappaG$, so that it is parametrically small only for $\xi\ll\kappaG$; it vanishes identically on the tensor modes with $b^\mu h_{\mu\nu}=0$, for which $\mathcal M^{\rm T}h=0$.  Solving the vector equation formally gives
\begin{equation}
 \beta_\mu=\beta_\mu^{\rm hom}+\partial_\mu\varphi+\frac{\xi}{\kappaG}\,\mathcal G_{\mu\nu}^{B}\,a(\Box)\,b_\alpha R^{(1)\alpha\nu} .
\label{betaFormalSolution}
\end{equation}
Substitution back into the metric equation produces curvature-squared operators controlled by the bumblebee Green function.  Consequently, the direct metric insertion determines the order-$\xi b^2$ tensor characteristic when the homogeneous vector excitation is absent, whereas the exchange of $\beta'_\mu$ begins at order $\xi^2$.  For perturbations with $h_{bb}\neq0$, such as the static field of Sec.~\ref{staticSec}, the gradient part of Eq.~\eqref{betaShift} contributes already at first order in $\xi$, through the last term of Eq.~\eqref{mixingTerm}.  Loop calculations and higher-order pole analyses require the full block structure.

The tree-level spectrum of the coupled system is given by the zeros of the determinant of the complete kernel, once the gauge redundancy is removed.  Evaluating this determinant for the local theory with $b^2\neq0$, we find that in the constrained theory, apart from factors that depend on the choice of gauge, it is proportional to
\begin{equation}
(b\cdot k)^2\left[k^2+\xi(b\cdot k)^2\right]^2\left\{\left[2\kappaG(1+\xi b^2)-\xi^2b^2\right]k^2+\xi^2(b\cdot k)^2\right\}^2 .
\label{vectorCone}
\end{equation}
The second factor corresponds to the two tensor modes and the third one to the two vector modes: the mixing with the metric displaces the Maxwell-like pole of Eq.~\eqref{bumblebeePropagator} from $k^2=0$ to a cone of its own, whose deformation is, at leading order in $\xi b^2$, that of the tensor cone multiplied by $\xi/(2\kappaG)$ (the two cones coincide for $\xi=2\kappaG$).  The first factor is the axial singularity already present in Eq.~\eqref{bumblebeeGreenSmooth}: at $b\cdot k=0$ the perturbation $\beta_\mu\propto k_\mu$ is a zero mode of the kernel.  For a smooth potential the determinant contains one more factor,
\begin{equation}
\xi^2\left[\kappaG(3+4\xi b^2)-2\xi^2b^2\right]k^2+\xi^3(2\xi-\kappaG)(b\cdot k)^2+2\kappaG^2\zeta(1+\xi b^2)^2 ,
\label{radialMode}
\end{equation}
which describes a massive mode: at leading order in $\xi b^2$, with $\xi/\kappaG$ fixed, it is proportional to $3\xi^2k^2+2\kappaG\zeta$, i.e.\ $k^2\simeq-2\kappaG\zeta/(3\xi^2)$.  Its mass grows without bound when $\xi\to0$, in agreement with the absence of a massive pole in Eq.~\eqref{bumblebeeGreenSmooth}.  In the matched completion every factor is multiplied by a power of the zero-free function $a(-k^2)$, so that Eqs.~\eqref{vectorCone} and \eqref{radialMode} also give the complete tree-level spectrum of the nonlocal theory.

We should highlight that the same block structure also organizes quantum corrections. In this case, after gauge fixing and inclusion of the corresponding ghost sector, the renormalized two-point function is the inverse of the one-particle-irreducible Hessian
\begin{equation}
 \boldsymbol\Gamma^{(2)}(k,b;\mu)=\mathcal K_{\rm full}(k,b)+\boldsymbol\Sigma(k,b;\mu), \qquad\boldsymbol\Sigma=
 \begin{pmatrix}
 \Sigma_{hh}&\Sigma_{hB}\\
 \Sigma_{Bh}&\Sigma_{BB}
 \end{pmatrix},
\label{quantumBlockHessian}
\end{equation}
where the sign convention for the self-energy has been absorbed into $\boldsymbol\Sigma$.  Since the vacuum contains $b_\mu$, each entry can depend independently on $k^2$ and $(b\cdot k)^2$ and must be decomposed in the enlarged tensor basis constructed from $\eta_{\mu\nu}$, $k_\mu$, and $b_\mu$.  Diffeomorphism Ward identities constrain the longitudinal metric components, but they do not force the radiative corrections to the Lorentz-invariant and LV form factors to coincide.  Schematically, in the selected tensor sector,
\begin{equation}
 \Gamma_{\TT}^{(2)}(k,b;\mu)=a(-k^2)\left[k^2+\xi(b\cdot k)^2\right]
 +\Sigma_{\TT}\!\left(k^2,(b\cdot k)^2;\mu\right).
\label{quantumCorrectedTT}
\end{equation}
The low-momentum analytic part of $\Sigma_{\TT}$ renormalizes the kinetic term, $\xi$, and higher-derivative operators.  Its non-analytic part contains logarithms and threshold branch cuts associated with massless graviton and bumblebee intermediate states.  Such cuts are ordinary features of a quantum effective propagator and should not be confused with additional fundamental tree-level poles.  The corrected pole positions and residues must instead be obtained from $\det\boldsymbol\Gamma^{(2)}=0$ and the derivatives of its eigenvalues at their zeros.

More generally, loops generate every diffeomorphism-invariant operator allowed by the broken-phase field content, including curvature bilinears with kernels depending on both $\Box$ and $B^\mu B^\nu\nabla_\mu\nabla_\nu$, as well as operators containing derivatives of $B_\mu$.  Therefore the tree-level matching of all sectors to the single form factor $a(\Box)$ in Eq.~\eqref{bumblebeeAction} is a renormalization condition rather than an automatically protected identity unless an additional symmetry enforces it.  Exponential suppression of a free propagator is also not, by itself, a proof of finiteness: nonlocal vertices carry their own momentum dependence, and the ultraviolet degree of divergence follows from the complete set of propagators, vertices, gauge-fixing terms, and ghosts \cite{TalaganisBiswasMazumdar2015,ModestoRachwal2014}.  Local bumblebee and LV quadratic gravity calculations already show that the preferred background enters the one-loop counterterm structure \cite{LehumNascimentoPetrovPorfirio2024,AlfaiaCarvalhoLehumNascimentoPetrovPorfirio2026}.  A quantum version of the pole-safe claim would consequently require an explicit computation of $\boldsymbol\Sigma$ and renormalization conditions preserving the matched tensor kernel; the present result is strictly the tree-level statement of Eq.~\eqref{polesafeInverse} below.

We now state the tensor-pole result.  Let us assume $a=c=\exp\gamma$ with $\gamma$ an entire function.  us consider first the naive dressing \eqref{nonminimalAction}.  By Eq.~\eqref{naiveIdentity}, the form factor $\mathcal H$ enters the quadratic action only through the linearization of $\Box(B^\mu B^\nu)$ [Appendix \ref{TTcurvature}, Eq.~\eqref{naiveQuadratic}], and in the Lorentz-covariant transverse-traceless sector one finds
\begin{align}
S^{(2)}_{\TT,\rm naive}=\frac{1}{8\kappaG}\int\dd^4x\Big[&h_{\mu\nu}\,a(\Box)\Box\,h^{\mu\nu}+\xi\,h_{\mu\nu}(b\cdot\partial)^2h^{\mu\nu}\nonumber\\
&+2\xi\,h_{b\mu}\Box\mathcal H(\Box)h_b{}^{\mu}-4\xi\,\beta^\mu\Box\mathcal H(\Box)h_{b\mu}\Big],\qquad h_{b\mu}\equiv b^\nu h_{\nu\mu} .
\label{naiveTT}
\end{align}
On the two physical tensor modes, $h_{b\mu}=0$, the inverse propagator is therefore
\begin{equation}
 \mathcal D_{\TT}^{-1}(k)=a(-k^2)k^2+\xi(b\cdot k)^2\qquad\hbox{for any }\mathcal H .
\label{localInsertionInverse}
\end{equation}
This is a valid low-energy effective denominator.  However, it is the sum of dressed and undressed terms, so its complex zeros depend on the full function and on the orientation of $b_\mu$.  A zero-free result does not follow.  In the matched completion \eqref{bumblebeeAction}, instead, the complete Hessian is the local one multiplied by $a$ (Appendix \ref{TTcurvature}), and in the tensor eigenspace
\begin{equation}
\mathcal D_{\TT}^{-1}(k)=a(-k^2)\left[k^2+\xi(b\cdot k)^2\right] .
\label{polesafeInverse}
\end{equation}
The zeros are those of the local deformed cone,
\begin{equation}
 \left(\eta^{\mu\nu}+\xi b^\mu b^\nu\right)k_\mu k_\nu=0,
\label{effectiveCone}
\end{equation}
because $a(z)$ has no zeros.  The propagator is consequently
\begin{equation}
 \mathcal D_{\TT}(k)=\frac{1}{a(-k^2)}\frac{1}{k^2+\xi(b\cdot k)^2}
\label{polesafeProp}
\end{equation}
inside that tensor eigenspace.  The residue is multiplied by $1/a(-k^2_{\rm pole})$.  It retains the Einstein sign when $a$ is positive on the relevant real axis, the cone has the standard time orientation, and $|k^2_{\rm pole}|\ll\Ms^2$ in the benchmark model. Here, we will use the following definition
\begin{equation}
\widetilde g^{\mu\nu}=\eta^{\mu\nu}+\xi b^\mu b^\nu .
\label{effectiveInverseMetric}
\end{equation}
A sufficient hyperbolicity condition is that $\widetilde g^{\mu\nu}$ matrix has one negative and three positive eigenvalues.  For $b^\mu=(b_0,\bm0)$, this requires $\xi b_0^2<1$ and for $b^\mu=(0,\bm b)$, it requires $1+\xi\bm b^2>0$.  The same factorization holds in every sector: at tree level the nonlocal theory has exactly the poles of the local bumblebee model, with residues divided by $a(-k^2_{\rm pole})$.  It therefore inherits the tensor cone together with all other sectors of the local propagator \cite{MalufAlmeidaCasanaFerreira2014,NascimentoPetrovVieira2021}, healthy or not.  The statement is limited to tree level around Minkowski spacetime.  It neither proves unitarity of the coupled metric-vector theory nor controls nonperturbative backgrounds.

The distinction between the naive dressing and the matched completion is especially transparent in a diagnostic kinematic sector satisfying
$(b\cdot k)^2=\alpha k^2$.  Since $[b_\mu]=1$, the parameter $\alpha$ has mass dimension two and $\xi\alpha$ is dimensionless.  This relation is not intended to describe every propagation direction.  For $a(-k^2)=\exp(k^2/\Ms^2)$ the pole condition of Eq.~\eqref{localInsertionInverse} becomes
\begin{equation}
   k^2\exp\left(\frac{k^2}{\Ms^2}\right)+\xi\alpha k^2=0 .
\end{equation}
The ordinary graviton pole \(k^2=0\) is still present.  The remaining condition is $\exp\left(\frac{k^2}{\Ms^2}\right)=-\xi\alpha$. Because the complex logarithm is multivalued, this equation has the tower of solutions: $k_n^2=\Ms^2\left[\ln|\xi\alpha|+\ii(2n+1)\pi\right]$, when \(\xi\alpha>0\), with $n\in\mathbb Z$; for $\xi\alpha<0$ the tower is $k_n^2=\Ms^2\left[\ln|\xi\alpha|+2\pi\ii n\right]$, whose $n=0$ member is a \emph{real} massive pole, $k^2=-\Ms^2\ln(1/|\xi\alpha|)$, with a residue of sign opposite to that of the graviton pole.  These are not low-energy physical poles in the perturbative regime, but they demonstrate that an undressed additive insertion does not preserve the strict entire-factor pole theorem.

An even cleaner scalar analogue is obtained from a denominator $D(z)=z\,\exp(z/\Ms^2)+\mu^2$, with $z\equiv k^2$. The zeros of $D(z)$ are given by
\begin{equation}
   z_n=\Ms^2\,W_n\!\left(-\frac{\mu^2}{\Ms^2}\right),
\label{LambertZeros}
\end{equation}
where \(W_n\) denotes the \(n\)-th branch of the Lambert function (cf. \cite{Nascimento:2025ngc}, where a similar result for the dispersion relations was obtained for a nonlocal spinor theory).  For $0<\mu^2<\Ms^2/\ee$, two of these zeros are real: $z_0\simeq-\mu^2$, the intended pole, and $z_{-1}<-\Ms^2$, where $D'(z)=\ee^{z/\Ms^2}(1+z/\Ms^2)$ is negative, i.e.\ a ghost-like massive pole.  The infinite branch structure is precisely what the zero-free entire multiplier was introduced to avoid.
In the dressed branch, the corresponding denominator is instead $D_{\rm safe}(z)=\exp(z/\Ms^2)\left(z+\mu^2\right)$, and the only zero is the intended local one, \(z=-\mu^2\).  This elementary comparison explains why the pole-safe prescription is not merely aesthetic.  It is the difference between multiplying a local LV wave operator by a zero-free function and adding an undressed LV operator to a nonlocal one.

\section{Applications}\label{sapp}

\subsection{Gravitational wave propagation}\label{waves}

Now, let us examine gravitational wave propagation. The pole-safe tensor cone yields the following dispersion relations:
\begin{equation}
 -\omega^2+\bm k^2+\xi(-b^0\omega+\bm b\cdot\bm k)^2=0 .
\label{generalDispersion}
\end{equation}
Solving perturbatively for $\omega=v_{\rm ph}|\bm k|$, with $\hatk\equiv\bm k/|\bm k|$, gives
\begin{equation}
 v_{\rm ph}(\hatk)=1+\frac{\xi}{2}\left(\bm b\cdot\hatk-b^0\right)^2+\order\left[(\xi b^2)^2\right].
\label{phaseVelocityGeneral}
\end{equation}
The group speed agrees at this order (for $\bm b$ neither parallel nor orthogonal to $\bm k$, its direction is tilted away from $\hatk$ by an angle of order $\xi b^2$) because the operator is still quadratic in $k_\mu$ and contains no frequency-dependent eigenvalues tower beyond the overall entire factor.  This entire factor changes the off-shell Green function and near-source behavior; it does not produce frequency dispersion of the physical pole in the pole-safe branch.  In the naive dressing with the form factor \eqref{functionA}, by contrast, the pole obeys $k^2\ee^{k^2/\Ms^2}=-\xi(b\cdot k)^2$, that is, $k^2\simeq-\xi(b\cdot k)^2\left[1+\xi(b\cdot k)^2/\Ms^2\right]$, and the phase velocity acquires a frequency dependence at order $\xi^2$.

For a purely timelike vacuum, $b^\mu=(b_t,\bm0)$,
\begin{equation}
 \omega^2=\frac{\bm k^2}{1-\xi b_t^2},\qquad v_{\rm ph}=\frac{1}{\sqrt{1-\xi b_t^2}}
 \simeq 1+\frac12\xi b_t^2 .
\label{timelikeGW}
\end{equation}
The effect is isotropic.  For a purely spacelike vacuum, $b^\mu=(0,\bm b)$,
\begin{equation}
 \omega^2=\bm k^2+\xi(\bm b\cdot\bm k)^2, \qquad
 v_{\rm ph}(\hatk)\simeq1+\frac12\xi(\bm b\cdot\hatk)^2 .
\label{spacelikeGW}
\end{equation}
The effect is anisotropic and vanishes for propagation orthogonal to $\bm b$ at this order.  The case $b\cdot k=0$ requires a separate comment.  The cone is then undeformed, $k^2=0$, but the two tensor modes of Sec.~\ref{s3} do not exist, because for a spacelike $b_\mu$ orthogonal to $k_\mu$ the conditions $k^\mu h_{\mu\nu}=b^\mu h_{\mu\nu}=0$ leave no radiative polarization.  The two transverse-traceless polarizations are nevertheless solutions of Eqs.~\eqref{linearVector} and \eqref{linearMetric}, with $R^{(1)}_{\mu\nu}=0$, when they are accompanied by the vector perturbation that the norm of $B_\mu$ requires,
\begin{equation}
\beta_\mu=\frac{b_\mu}{2b^2}\,b^\alpha b^\beta h_{\alpha\beta} .
\label{orthogonalWave}
\end{equation}
For instance, for $k^\mu=(p,0,0,p)$ and $b^\mu=(0,b_s,0,0)$ the wave $h_{11}=-h_{22}=H_+$, $h_{12}=h_{21}=H_\times$ carries $\beta_1=b_sH_+/2$: the polarization with $b^\alpha b^\beta h_{\alpha\beta}\neq0$ is a mixed metric--vector wave.  Within the tensor eigenspace, transversality may be expressed with respect to the effective inverse metric \eqref{effectiveInverseMetric}, up to order-$\xi b^2$ field redefinitions.  This does not determine the complete polarization content: away from the two tensor eigenmodes the enlarged projector basis involving $b_\mu$ is required, and the local limit must reproduce the known orientation-dependent bumblebee constraints \cite{LiangXuLuShao2022,Amarilo2024}.

Before we proceed further, it is instructive to compare this result with earlier analyses of waves in LV linearized gravity.  In the paper \cite{FerrariGomesNascimentoPassosPetrovDaSilva2007} a one-derivative deformation {of the linearized Einstein gravity, containing the Levi-Civita tensor and a fixed preferred direction was studied.  The original deformation breaks the linearized gauge symmetry, which can be restored by a Stueckelberg vector, and its two circular tensor combinations have positive-frequency branches of the form $E_\pm=\sqrt{p^2+\theta^2}\pm\theta$, with $\theta$ is the LV parameter.  The polarization-dependent phase velocities constitute vacuum birefringence.  Our operator is instead the parity-even, dimension-four aether-like structure generated by a dynamical bumblebee vacuum.  In the constrained tensor sector both polarizations obey the same Eq.~\eqref{generalDispersion}; hence the order-$\xi$ effect found here is anisotropic but nonbirefringent.  Polarization splitting could still arise outside this sector or from radiatively generated parity-odd operators, neither of which is included in the present tree-level calculation.

On the other hand, in Ref.~\cite{NascimentoPetrovVieira2021}, the authors analyze plane waves generated by LV operators with $3\leq d\leq6$.  For the dimension-four aether-like case, it identifies the characteristic $p^2+\xi(b\cdot p)^2=0$, together with a second structure $(b\cdot p)^2-b^2p^2=0$ that is associated with the problematic sector of the local propagator.  Equation~\eqref{effectiveCone} is the nonlocal matched continuation of the first characteristic.  The second one is not present in the constrained two-tensor eigenspace used here, and it does not appear among the factors of the complete determinant, Eqs.~\eqref{vectorCone} and \eqref{radialMode}, in which the vector is dynamical.  The higher-derivative examples in that work also show why factorization matters: an additive polynomial correction can leave an ordinary $p^2=0$ branch alongside another factor.  In the present matched completion, the zero-free function $a(-k^2)$ multiplies the already deformed characteristic and therefore creates no independent higher-derivative wave branch.

The retarded Green function in the pole-safe tensor sector can be represented formally as
\begin{equation}
 G_{\rm ret}^{\rm NL}=a(\Box_{\eta})^{-1}G_{\rm ret}^{\widetilde g},
\label{retardedFormal}
\end{equation}
where $G_{\rm ret}^{\widetilde g}$ is a retarded inverse of $\widetilde g^{\mu\nu}\partial_\mu\partial_\nu$, while $a(\Box_\eta)$ is the form factor appearing in the original flat-background action.  The two constant-coefficient operators commute.  Equation \eqref{retardedFormal} separates the characteristic cone from the nonlocal off-shell profile, but it does not by itself determine causal support: a contour prescription and the functional domain of the entire operator must be specified.
If matter is minimally coupled to $g_{\mu\nu}$, Eqs.~\eqref{timelikeGW} and \eqref{spacelikeGW} can be compared with electromagnetic signals.  Multimessenger analyses in related bumblebee realizations give representative bounds of order $|\xi|b^2\lesssim10^{-15}$ for timelike backgrounds and spacelike backgrounds aligned with the propagation direction \cite{AbbottGW170817,AbbottMM2017,AraujoFilho2026}.  This number is indicative rather than universal: a global analysis must transform the fixed coefficients to the observational frame and combine sources from different sky directions.

\subsection{Sourced static metric and exact anisotropic kernels}\label{staticSec}

A Newtonian potential cannot be inferred from the TT propagator alone because $h_{00}$ belongs to the sourced scalar and constraint sectors.  We instead solve the coupled equations \eqref{linearVector} and \eqref{linearMetric} for a static pressureless source, $T^{\rm m}_{00}=\rho$, and a purely spacelike vacuum, $b^\mu=(0,\bm b)$.  We work in the constrained sector and set the homogeneous vector excitation to zero.  Because Eqs.~\eqref{linearVector} and \eqref{linearMetric} are the local equations acted on by $a(\Box)$, every sourced solution is the local one acted on by $a(\Box)^{-1}$.  As shown in Appendix~\ref{staticApp}, the time-time component of the metric perturbation obeys, to all orders in $\xi$,
\begin{align}
&a(\nabla^2)\left[\nabla^2+\xi(\bm b\cdot\nabla)^2\right]h_{00}(\bm r)=-\kappaG\rho(\bm r),
\label{staticEquation}\\
&h_{00}(\bm k)=\frac{\kappaG\,\rho(\bm k)}{a(-\bm k^2)\left[\bm k^2+\xi(\bm b\cdot\bm k)^2\right]} ,
\label{staticResponse}
\end{align}
where $h_{00}(\bm k)$ and $\rho(\bm k)$ are spatial Fourier transforms.  The operator acting on $h_{00}$ is the static limit of the tensor kernel \eqref{polesafeInverse}.  The vector is not inert in this solution: although $b_\mu T^{\mu\nu}_{\rm m}=0$, the norm constraint $2b\cdot\beta=b^\mu b^\nu h_{\mu\nu}$ forces the gradient perturbation of Eq.~\eqref{betaShift}, which has no field strength but contributes to Eq.~\eqref{linearMetric} at first order in $\xi$.  Expanding in $\xi$,
\begin{equation}
h_{00}(\bm k)=\frac{\kappaG\,\rho(\bm k)}{a(-\bm k^2)\,\bm k^2}\left[1-\xi\frac{(\bm b\cdot\bm k)^2}{\bm k^2}\right]+\order(\xi^2) .
\label{staticFirstOrder}
\end{equation}
For a static point mass, $\rho=M\delta^3(\bm r)$, and the form factor \eqref{functionA}, the first term is $2U_{\rm NL}$, with
\begin{equation}
U_{\rm NL}(r)=4\pi GM\int\frac{\dd^3k}{(2\pi)^3}
\frac{\ee^{\ii\bm k\cdot\bm r}\ee^{-\bm k^2/\Ms^2}}{\bm k^2}
=\frac{GM}{r}\mathcal E(r),
\label{UNL}
\end{equation}
in agreement with the standard Gaussian ghost-free potential \cite{EdholmKoshelevMazumdar2016},
where
\begin{equation}
\mathcal E(r)=\erf\left(\frac{\Ms r}{2}\right),
\qquad
\mathcal Q(r)=\ee^{-\Ms^2r^2/4}.
\end{equation}
The smeared tensor potential entering the SME metric is
\begin{align}
U_{\rm NL}^{ij}(\bm r)=4\pi GM\int\frac{\dd^3k}{(2\pi)^3}
\ee^{\ii\bm k\cdot\bm r}\ee^{-\bm k^2/\Ms^2}
\left(\frac{\delta^{ij}}{\bm k^2}-\frac{2k^ik^j}{(\bm k^2)^2}\right),
\label{UNLij}
\end{align}
and satisfies $U_{\rm NL}^{ii}=U_{\rm NL}$.

To evaluate its contraction with the preferred direction, define
\begin{equation}
\mathcal I_{ij}(\bm r)=\int\frac{\dd^3k}{(2\pi)^3}
\frac{\ee^{\ii\bm k\cdot\bm r}\ee^{-\bm k^2/\Ms^2}k_i k_j}{(\bm k^2)^2} .
\label{Iij}
\end{equation}
Rotational covariance gives, with $\hatr\equiv\bm r/r$,
\begin{equation}
4\pi b_i b_j\mathcal I_{ij}=b^2\mathcal A(r)
+(\bm b\cdot\hatr)^2\mathcal B(r),
\label{IAB}
\end{equation}
with kernels exact in $\Ms r$,
\begin{align}
\mathcal A(r)=&\frac{1}{r^3}\left[\left(\frac{r^2}{2}-\frac{1}{\Ms^2}\right)\mathcal E(r)
+\frac{r}{\Ms\sqrt\pi}\mathcal Q(r)\right],
\label{Akernel}\\
\mathcal B(r)=&-\frac{\mathcal E(r)}{2r}+\frac{3\mathcal E(r)}{\Ms^2r^3}
-\frac{3\mathcal Q(r)}{\Ms\sqrt\pi r^2}.
\label{Bkernel}
\end{align}
It follows that
\begin{equation}
b_i b_j U_{\rm NL}^{ij}=GM\left[\frac{b^2\mathcal E(r)}{r}
-2b^2\mathcal A(r)-2(\bm b\cdot\hatr)^2\mathcal B(r)\right].
\label{bUij}
\end{equation}

The second term of Eq.~\eqref{staticFirstOrder} is $-\xi\kappaG M\,b_ib_j\mathcal I_{ij}$, so that, by Eq.~\eqref{IAB},
\begin{align}
g_{00}={}&-1+2U_{\rm NL}
-2\xi GM\left[b^2\mathcal A(r)+(\bm b\cdot\hatr)^2\mathcal B(r)\right]
+\order(\xi^2),
\label{g00NL}
\end{align}
where $G=\kappaG/8\pi$ is the constant of the action \eqref{localAction}.  Defining $g_{00}=-(1+2\Phi)$ therefore yields the sourced potential
\begin{equation}
\Phi(\bm r)=-\frac{GM\mathcal E(r)}{r}
+\xi GM\left[b^2\mathcal A(r)+(\bm b\cdot\hatr)^2\mathcal B(r)\right]
+\order(\xi^2).
\label{PhiAB}
\end{equation}
It is instructive to compare this result with the standard post-Newtonian SME metric,
$g_{00}=-1+2U+3\bar s^{00}U+\bar s^{ij}U^{ij}$ \cite{BaileyKostelecky2006}.  For a purely spacelike vacuum, Eq.~\eqref{sbarMap} gives $\bar s^{00}=\xi b^2/4$ and $\bar s^{ij}=\xi(b^ib^j-\delta^{ij}b^2/4)$.  With the smeared potentials \eqref{UNL} and \eqref{UNLij}, Eq.~\eqref{bUij} gives $3\bar s^{00}U+\bar s^{ij}U^{ij}=\xi GM[3b^2\mathcal E/(2r)-2b^2\mathcal A-2(\bm b\cdot\hatr)^2\mathcal B]$.  This reproduces Eq.~\eqref{g00NL} to first order in $\xi$ if the potentials of the SME expression are defined with the constant
\begin{equation}
G_{\rm SME}=G\left(1-\frac34\xi b^2\right)
\label{GSME}
\end{equation}
instead of $G$.  The direction-dependent part of the static field is thus that of the minimal SME with the coefficients \eqref{sbarMap}, while the isotropic term of the SME expression amounts to a renormalization of Newton's constant, which differs from the rescaling $G\to G/(1+\xi b^2/4)$ suggested by the trace term of Eq.~\eqref{traceTraceless}.

Although Eqs.~\eqref{Akernel} and \eqref{Bkernel} contain inverse powers of $r$, their expansions are regular:
\begin{align}
\mathcal A(r)=&\frac{\Ms}{3\sqrt\pi}-\frac{\Ms^3r^2}{60\sqrt\pi}+\order(r^4),
\label{Asmall}\\
\mathcal B(r)=&-\frac{\Ms^3r^2}{30\sqrt\pi}+\order(r^4).
\label{Bsmall}
\end{align}
Consequently,
\begin{equation}
\Phi(0)=-\frac{GM\Ms}{\sqrt\pi}\left(1-\frac{1}{3}\xi b^2\right)+\order(\xi^2),
\label{PhiOrigin}
\end{equation}
and the direction-dependent term vanishes at the origin.  Equation \eqref{staticResponse} gives this value to all orders, $\Phi(0)=-(GM\Ms/\sqrt\pi)\,\arctan(\sqrt{\xi b^2})/\sqrt{\xi b^2}$ for $\xi b^2>0$.  At large distances,
\begin{align}
\mathcal A(r)=&\frac{1}{2r}-\frac{1}{\Ms^2r^3}+\order(\mathcal Q),
\label{Alarge}\\
\mathcal B(r)=&-\frac{1}{2r}+\frac{3}{\Ms^2r^3}+\order(\mathcal Q),
\label{Blarge}
\end{align}
so
\begin{equation}
\Phi(\bm r)=-\frac{GM}{r}
+\frac{\xi GM}{2r}\left[b^2-(\bm b\cdot\hatr)^2\right]
+\order\left(\frac{\xi}{\Ms^2r^3},\xi^2,\mathcal Q\right).
\label{PhiLarge}
\end{equation}
At leading order in $1/(\Ms r)$ the nonlocal factor drops out of Eq.~\eqref{staticEquation}, which is then solved exactly by $\Phi=-GM/\sqrt{r^2+\xi[b^2r^2-(\bm b\cdot\bm r)^2]}$; this requires $1+\xi b^2>0$, the hyperbolicity condition of Sec.~\ref{s3}.  With $\cos\theta=\bm b\cdot\hatr/|\bm b|$, the correction in Eq.~\eqref{PhiLarge} looks like $(\xi GMb^2/3r)[1-P_2(\cos\theta)]$: its isotropic part can be absorbed into the measured Newton constant; the remaining $P_2(\cos\theta)$ component is the observable preferred-direction deformation.  Equations \eqref{g00NL} and \eqref{PhiAB} are exact in $\Ms r$ but perturbative in $\xi$.  They apply to the constrained sector of the matched completion.  A smooth potential with an active radial response requires solving Eqs.~\eqref{linearVector} and \eqref{linearMetric} simultaneously and can generate additional post-Newtonian structures \cite{ZhuLi2026}; Eq.~\eqref{staticResponse} is recovered at momenta well below the mass of the mode \eqref{radialMode}. In the matched completion, these are smeared by the same operator $a(\nabla^2)^{-1}$.

\subsection{Ricci-flat solutions}

Let us examine the vacuum condition $R_{\mu\nu}=0$. It is important to mention that this condition is stronger than the modified field equations and therefore selects only a restricted branch of the present theory.  At the linearized level, a transverse-traceless perturbation satisfies
\begin{equation}
 R_{\mu\nu}^{(1)}=-\frac12\Box_\eta h_{\mu\nu}^{\TT}.
\end{equation}
Thus, a nontrivial Ricci-flat plane wave has $k^2=0$. By combining this requirement with Eq.~\eqref{effectiveCone}, we have $k^2=0$ and $\xi(b\cdot k)^2=0$.
For $\xi\neq0$, the usual Ricci-flat wave consequently survives only when $b\cdot k=0$.  For a purely spacelike vacuum this is propagation orthogonal to $\bm b$, exactly the direction for which Eq.~\eqref{spacelikeGW} becomes undeformed (the corresponding solution is given in Eq.~\eqref{orthogonalWave}).  A purely timelike nonzero vacuum admits no finite-frequency wave satisfying $b\cdot k=0$.  In all other directions the modified vacuum wave is a valid solution of the bumblebee equations but has $R_{\mu\nu}^{(1)}=\order(\xi b^2)$ rather than zero.

There is also a sufficient condition for a nonlinear Ricci-flat branch. Let us take $T_{\mu\nu}^{\rm m}=0$, place the vector at the potential minimum, and require
$R_{\mu\nu}=\nabla_\mu B_\nu=0$ and $V=V'=0$. Then, $B_{\mu\nu}=0$, $T_{\mu\nu}^{B}=0$, {$X_{\mu\nu}=0$ and $\mathcal Z_\mu=0$, so that $\hat g_{\mu\nu}=g_{\mu\nu}$, $\hat B_\mu=B_\mu$ and $\mathcal E^{B}_{\mu\nu}=0=\mathcal V^\mu$; by Eq.~\eqref{NUvanish} the bumblebee sector does not contribute to the field equations.  In the Ricci-only realization of the matched gravitational sector, $\mathcal F_3=0$ and $\mathcal F_2=-2\mathcal F_1$, the remaining nonlocal corrections also vanish identically; hence every Ricci-flat metric compatible with a parallel vacuum vector is an exact solution.  More generally, by Eq.~\eqref{NUvanish}, every solution of the \emph{local} bumblebee equations with $R_{\mu\nu}=0$ and $\mathcal Z_\mu=0$ is an exact solution of the nonlocal theory with the Ricci-only gravitational sector.  By contrast, for a genuinely nonlocal Weyl form factor $\mathcal F_3(\Box)$, Ricci-flatness alone does not generally eliminate $E_{\mu\nu}^{(3)}$, because derivatives of $\mathcal F_3(\Box)C_{\mu\nu\rho\sigma}$ and the associated $\delta\Box$ terms can survive.  That case must be checked for the particular geometry and form factor.

Black holes make it useful to separate the gravitational condition from the bumblebee condition.  In the Ricci-only weakly nonlocal gravitational sector, Schwarzschild and Kerr are Ricci-flat away from their singular sets, and therefore remain exact classical vacuum metrics \cite{LiModestoRachwal2015}.  This persistence does not amount to singularity resolution: an unchanged Schwarzschild or Kerr branch retains, respectively, the central or ring curvature singularity.  Moreover, it solves the coupled theory only if the accompanying bumblebee configuration also satisfies its own equation and contributes no uncancelled effective stress tensor.  As noted above, neither conclusion follows automatically when a nonlocal Weyl form factor is present.

A nontrivial example is available if the potential admits a null vacuum (this requires a potential minimized at vanishing norm, e.g.\ a function of $X=B_\mu B^\mu$, instead of the choice $X=B_\mu B^\mu\pm b^2$ with nonzero $b^2$ used so far).  A Ricci-flat Brinkmann wave
\begin{equation}
 \dd s^2=-2\dd u\dd v+H(u,x,y)\dd u^2+\dd x^2+\dd y^2,
 \qquad (\partial_x^2+\partial_y^2)H=0,
\label{ricciFlatPPwave}
\end{equation}
possesses the covariantly constant null one-form $\ell_\mu\dd x^\mu=\dd u$; choosing $B_\mu=b\ell_\mu$ fulfills the conditions above.  Einstein pp-waves are also known to persist as sourceless solutions in broad ghost-free infinite-derivative models \cite{Kilicarslan2019}.  For a non-null parallel vacuum vector, however, a four-dimensional Ricci-flat geometry locally splits off the parallel direction, and the remaining three-dimensional Ricci-flat factor is flat.  Thus Minkowski spacetime is the robust timelike/spacelike example on this sufficient branch.  Schwarzschild or Kerr is not automatically a solution with a nonzero bumblebee vacuum: it would require a nonparallel, stress-free vector configuration whose kinetic, nonminimal, and nonlocal contributions cancel in the complete coupled equations.

The familiar exact Schwarzschild-like solution of the local fixed-norm bumblebee model illustrates the generic alternative \cite{CasanaCavalcantePoulisSantos2018}.  For a radial spacelike vacuum, it has
\begin{equation}
 \dd s^2=-f(r)\dd t^2+\frac{1+\ell_{\rm B}}{f(r)}\dd r^2+r^2\dd\Omega_2^2,
\label{schwarzschildLikeBumblebee}
\end{equation}
where $\ell_{\rm B}=\xi b^2$ and the metric function $f(r)$ reads
\begin{align}
f(r)=1-\frac{2M}{r}.    
\end{align}
Although the horizon remains at $r=2M$, its Ricci scalar is
$R=2\ell_{\rm B}/[(1+\ell_{\rm B})r^2]$; hence it lies outside the $R_{\mu\nu}=0$ branch whenever $\ell_{\rm B}\neq0$, and the curvature singularity at $r=0$ persists.  In this usage ``vacuum'' means absence of ordinary matter, not vanishing Ricci curvature: the bumblebee supplies an effective source.  Broader static spherical families, generally requiring numerical construction at nonzero coupling, display the same distinction \cite{XuLiangShao2023}.

There are nevertheless special stealth exceptions.  In the local theory with $V=0$ and the tuned coupling $\xi_1=2\kappa$ (in the conventions of Ref.~\cite{XuMaiLiang2026}), a nontrivial vector can accompany an exact Schwarzschild or Kerr metric.  Its Maxwell and nonminimal contributions cancel, leaving $G_{\mu\nu}=0$ despite $B_\mu\neq0$.  This branch is coupling-dependent and does not obey the parallel fixed-norm conditions we discussed previously.  In the present nonlocal model its fate is decided by Eq.~\eqref{NUvanish}: a local vacuum solution with $R_{\mu\nu}=0$ has $\mathcal E^{B}_{\mu\nu}=0=\mathcal V^\mu$ and, for $V=0$, $\mathcal Z_\mu=\D_\mu\D_\nu B^\nu$.  In Boyer-Lindquist coordinates the stealth Kerr profile of Ref.~\cite{XuMaiLiang2026} is $B_\mu=-\lambda_0\,g_{\mu t}$ with a constant $\lambda_0$, i.e.\ $B^\mu=-\lambda_0(\partial_t)^\mu$ is proportional to the stationary Killing vector.  Therefore $\D_\nu B^\nu=0$ and $\mathcal Z_\mu=0$, and with the Ricci-only gravitational sector the stealth Kerr configuration, together with its Schwarzschild limit, is an exact solution of the nonlocal theory as well.  Its norm, $B_\mu B^\mu=\lambda_0^2g_{tt}$, is not constant, so that this branch belongs to the potential-free theory and not to the fixed-norm one.  In summary, Ricci-flat black holes can occur only for branches where both the pure-gravity correction and the complete bumblebee contribution vanish or cancel; generic bumblebee black holes are instead deformed and need not be Ricci-flat.

\section{Conclusion}\label{s4}

In this work, we have constructed a version of nonlocal bumblebee gravity.  The key point is that nonlocal ghost freedom is a multiplicative statement about the kinetic operator.  Therefore, a LV bumblebee insertion must be dressed with care.  Dressing the nonminimal operator alone, $B^\mu B^\nu\mathcal H(\Box)R_{\mu\nu}$, does not achieve this for any $\mathcal H$, because around a constant vacuum the form factor drops out of the cone deformation.  The matched completion \eqref{bumblebeeAction}, in which the local bumblebee action is evaluated on smeared fields, achieves: around the broken Minkowski vacuum, the spin-2 inverse propagator factorizes into a zero-free entire form factor and the usual bumblebee-deformed cone. The resulting theory has a clear physical interpretation.  At long wavelengths it is the standard bumblebee/SME model with $\bar s^{\mu\nu}=\xi(b^\mu b^\nu-\eta^{\mu\nu}b^2/4)$.  Gravitational waves propagate on the effective cone $(\eta^{\mu\nu}+\xi b^\mu b^\nu)k_\mu k_\nu=0$.  Static fields are regularized at the origin by the nonlocal scale and receive finite anisotropic corrections aligned with the bumblebee vacuum.  The exact kernels \eqref{Akernel} and \eqref{Bkernel} make this separation explicit.

At the same time, the paper avoids overstating what has been proven.  The pole-safe result is a tree-level statement around a simple vacuum.  The complete coupled metric-vector unitarity, the nonlinear retarded Green function, and the background-field renormalization remain open.  These are not weaknesses to hide; they are the natural next calculations.  The value of the present construction is that those future calculations can now be formulated around a nonlocal action whose infrared physics, quadratic pole structure, and static Green functions are under analytic control.

A possible continuation of this paper could consist in studies of other exact solutions in this theory, as well as in studying of quantum corrections in such a theory. We plan to perform these studies in forthcoming papers.

\begin{acknowledgments}

\hspace{0.5cm} The authors thank the  Coordena\c{c}\~{a}o de Aperfei\c{c}oamento de Pessoal de N\'{i}vel Superior (CAPES), Paraiba State Research Foundation (FAPESQ-PB) and the Conselho Nacional de Desenvolvimento Cient\'{i}fico e Tecnol\'{o}gico (CNPq). Fernando Belchior would like to express gratitude to the Conselho Nacional de Desenvolvimento Cient\'{i}fico e Tecnol\'{o}gico CNPq for grant No. 151845/2025-5.  Albert Yu. Petrov thanks the Brazilian agency FAPESQ-PB (process No. 150891/2023-7) and CNPq (grant No. 303777/2023-0).  Paulo J. Porf\'irio thanks the Brazilian agency FAPESQ-PB (process No. 150891/2023-7) and CNPq (PQ–C grant, process No. 307011/2026-7).

{\bf Conflicts of interests:} The authors declare no competing interests.

{\bf Data availability statement:} No data were generated or studied within this paper.

\end{acknowledgments}

\appendix

\section{Self-adjoint entire operators}\label{selfadjoint}

For scalar test functions $A$ and $B$ satisfying boundary conditions that remove surface terms,
\begin{equation}
 \int\dd^4x\sqrt{-g}\,A\Box B=\int\dd^4x\sqrt{-g}\,(\Box A)B .
\end{equation}
By iteration,
\begin{equation}
 \int\sqrt{-g}\,A\Box^nB=\int\sqrt{-g}\,(\Box^nA)B .
\end{equation}
Therefore any analytic function $\mathcal F(\Box)=\sum_n f_n\Box^n$ is formally self-adjoint:
\begin{equation}
 \int\sqrt{-g}\,A\mathcal F(\Box)B=\int\sqrt{-g}\,B\mathcal F(\Box)A .
\end{equation}
The corresponding tensor identity is equally direct.  Metric compatibility gives, for tensors of the same rank and symmetry,
\begin{equation}
\int\sqrt{-g}\,A^{\mu_1\cdots\mu_p}\Box B_{\mu_1\cdots\mu_p}
=\int\sqrt{-g}\,(\Box A^{\mu_1\cdots\mu_p})B_{\mu_1\cdots\mu_p}.
\end{equation}
No curvature commutator is required to establish this statement.  Curvature terms appear only if the individual covariant derivatives are subsequently reordered.  Thus the two terms in Eq.~\eqref{nonminimalAction} define the same action functional, while their symmetric display makes the bilinear structure manifest.  Variations of $\Box$ with respect to the metric still generate the connection terms represented by Eqs.~\eqref{ThetaDef} and \eqref{varthetaDef}.  Writing $\mathcal H(\Box)=1+\{[\mathcal H(\Box)-1]/\Box\}\Box$ in $\int\sqrt{-g}\,R_{\mu\nu}\mathcal H(\Box)(B^\mu B^\nu)$ gives Eq.~\eqref{naiveIdentity}.

\section{Factorization of the quadratic action}\label{TTcurvature}

This appendix proves the factorization used in Sec.~\ref{s3} and derives the quadratic action of the naive dressing.

\emph{Matched completion.}  Let $\Psi=(h_{\mu\nu},\beta_\mu)$ and let $S^{(2)}_{\rm loc}[\Psi]=\frac12\langle\Psi,\mathcal K_{\rm loc}\Psi\rangle$ be the quadratic action of the local model \eqref{localAction} around the LV Minkowski vacuum, with $\mathcal K_{\rm loc}=\mathcal K^{\rm EH}_{\rm loc}+\mathcal K^{B}_{\rm loc}$ the sum of the Einstein-Hilbert and bumblebee kernels.  With $\chi_\mu\equiv\partial^\rho h_{\rho\mu}-\frac12\partial_\mu h$, Eq.~\eqref{linearRicci} and the linearization of Eq.~\eqref{Zdef} give
\begin{equation}
-2R^{(1)}_{\mu\nu}=\Box h_{\mu\nu}-\partial_\mu\chi_\nu-\partial_\nu\chi_\mu,\qquad
\mathcal Z^{(1)}_\mu=\Box\beta_\mu-b^\alpha\partial_\mu\chi_\alpha .
\label{RZlinear}
\end{equation}
Since $1+\Box\,\mathcal S(\Box)=\sqrt{a(\Box)}$, the fluctuations of the smeared fields \eqref{smearedFields} are therefore
\begin{equation}
\hat h_{\mu\nu}=\sqrt{a(\Box)}\,h_{\mu\nu}-\partial_\mu\tau_\nu-\partial_\nu\tau_\mu,\qquad
\hat\beta_\mu=\sqrt{a(\Box)}\,\beta_\mu-b^\alpha\partial_\mu\tau_\alpha,\qquad
\tau_\mu\equiv\mathcal S(\Box)\chi_\mu .
\label{hattedFluct}
\end{equation}
Under a linearized diffeomorphism $\delta h_{\mu\nu}=\partial_\mu\epsilon_\nu+\partial_\nu\epsilon_\mu$ and $\delta\beta_\mu=b_\alpha\partial_\mu\epsilon^\alpha$, so that $(\hat h_{\mu\nu},\hat\beta_\mu)$ differs from $\sqrt{a(\Box)}\,(h_{\mu\nu},\beta_\mu)$ by a diffeomorphism with $\epsilon_\mu=-\tau_\mu$.  The local bumblebee action $S_B^{\rm loc}$ is diffeomorphism invariant, and $\mathcal E^B_{\mu\nu}$ and $\mathcal V^\mu$ vanish on the vacuum; hence its quadratic part is invariant under linearized diffeomorphisms and receives no contribution from the second-order parts of the smeared fields.  Consequently
\begin{equation}
S_B^{(2)}[h,\beta]=S^{(2)}_{B,\rm loc}\!\left[\sqrt a\,h,\sqrt a\,\beta\right]=\frac12\langle\Psi,\mathcal K^{B}_{\rm loc}\,a(\Box)\,\Psi\rangle ,
\label{completionQuadratic}
\end{equation}
where we used that at constant $b_\mu$ the form factor commutes with $\mathcal K^B_{\rm loc}$.  The curvature-squared terms of Eq.~\eqref{gravAction} with $a=c$ dress the Einstein-Hilbert kernel by the same factor, so that
\begin{equation}
S^{(2)}[\Psi]=\frac12\langle\Psi,\mathcal K_{\rm loc}\,a(\Box)\,\Psi\rangle ,\qquad\hbox{i.e.}\qquad \mathcal K_{\rm full}(k)=a(-k^2)\,\mathcal K_{\rm loc}(k) .
\label{completeTensorKernel}
\end{equation}
The linearized equations are thus Eqs.~\eqref{linearVector} and \eqref{linearMetric}; this is property (ii) of Sec.~\ref{s2}.  Let $\mathbb P_T(k,b)$ denote the projector onto the two tensor eigenmodes of the local model (transverse, traceless, $b^\mu h_{\mu\nu}=0$, for $b\cdot k\neq0$), on which the local kernel reduces to $k^2+\xi(b\cdot k)^2$, up to a positive normalization fixed by the Einstein term, and the metric-vector mixing vanishes \cite{MalufAlmeidaCasanaFerreira2014}.  Projecting Eq.~\eqref{completeTensorKernel} gives Eq.~\eqref{polesafeInverse}.

\emph{Naive dressing.}  For the model \eqref{nonminimalAction}, Eq.~\eqref{naiveIdentity} shows that the $\mathcal H$-dependent part of the action is $\frac{\xi}{2\kappaG}\int\dd^4x\sqrt{-g}\,R_{\mu\nu}\widetilde{\mathcal H}(\Box)\,\Box(B^\mu B^\nu)$, with $\widetilde{\mathcal H}(\Box)\equiv[\mathcal H(\Box)-1]/\Box$.  Both $R_{\mu\nu}$ and $\Box(B^\mu B^\nu)$ vanish on the vacuum, and $[\Box(B^\mu B^\nu)]^{(1)}=b^\mu(\Box B^\nu)^{(1)}+b^\nu(\Box B^\mu)^{(1)}$, so that
\begin{align}
S^{(2)}_{\xi,\rm naive}-S^{(2)}_{\xi}=&\frac{\xi}{\kappaG}\int\dd^4x\,b^\mu R^{(1)}_{\mu\nu}\,\widetilde{\mathcal H}(\Box)\,(\Box B^\nu)^{(1)},\nonumber\\
(\Box B^\nu)^{(1)}=&\Box\beta^\nu-\frac12\Box h^{\nu}{}_{\alpha}b^\alpha+\frac12(b\cdot\partial)\partial_\alpha h^{\alpha\nu}-\frac12\partial^\nu\partial^\alpha h_{\alpha\beta}b^\beta ,
\label{naiveQuadratic}
\end{align}
where $S^{(2)}_\xi$ is the local expression \eqref{SxiQuadraticStructure}.  For transverse-traceless $h_{\mu\nu}$ one has $R^{(1)}_{\mu\nu}=-\frac12\Box h_{\mu\nu}$ and $(\Box B^\nu)^{(1)}=\Box\beta^\nu-\frac12\Box h_b{}^\nu$, while the local expression reduces to
\begin{equation}
S^{(2)}_{\xi}\Big|_{\TT}=\frac{\xi}{2\kappaG}\int\dd^4x\left[\frac14h_{\mu\nu}(b\cdot\partial)^2h^{\mu\nu}+\frac12h_{b\mu}\Box h_b{}^\mu-\beta^\mu\Box h_{b\mu}\right].
\label{localTT}
\end{equation}
Adding the two contributions gives Eq.~\eqref{naiveTT}.  The $\mathcal H$-dependent terms are proportional to $h_{b\mu}$ and vanish on the physical tensor modes, which proves Eq.~\eqref{localInsertionInverse}: the term $\xi h_{\mu\nu}(b\cdot\partial)^2h^{\mu\nu}$ that deforms the cone originates from $b^\mu b^\nu R^{(2)}_{\mu\nu}$ and is not dressed.

\section{Derivation of the smeared anisotropic potential}\label{potential}

The isotropic Green function is
\begin{equation}
 \calG(r)=\int\frac{\dd^3k}{(2\pi)^3}\frac{\ee^{\ii\bm k\cdot\bm r}\ee^{-\bm k^2/\Ms^2}}{\bm k^2}=\frac{1}{4\pi r}\erf\left(\frac{\Ms r}{2}\right).
\end{equation}
To compute Eq.~\eqref{Iij}, introduce
\begin{equation}
 J(r)=\int\frac{\dd^3k}{(2\pi)^3}\frac{\ee^{\ii\bm k\cdot\bm r}\ee^{-\bm k^2/\Ms^2}}{(\bm k^2)^2},
 \qquad \nabla^2J(r)=-\calG(r).
\end{equation}
The integral defining $J$ has an $r$-independent infrared divergence.  It is understood modulo that constant, or equivalently with a small mass regulator that is removed after taking two derivatives.  The tensor $\mathcal I_{ij}=-\partial_i\partial_jJ$ is infrared finite.  Solving $(r^2J')'=-r^2\calG(r)$ with $J'(0)=0$ gives
\begin{equation}
 J'(r)=-\frac{1}{4\pi r^2}\left[\left(\frac{r^2}{2}-\frac{1}{\Ms^2}\right)\erf\left(\frac{\Ms r}{2}\right)+\frac{r}{\Ms\sqrt\pi}\ee^{-\Ms^2r^2/4}\right].
\end{equation}
Using
\begin{equation}
 \partial_i\partial_jJ=J''\hat r_i\hat r_j+\frac{J'}{r}(\delta_{ij}-\hat r_i\hat r_j)
\end{equation}
and $J''+2J'/r=-\calG$, we obtain
\begin{align}
4\pi b_i b_j\mathcal I_{ij}=&b^2\mathcal A(r)+(\bm b\cdot\hatr)^2\mathcal B(r),\\
\mathcal A(r)=&-4\pi\frac{J'}{r},\\
\mathcal B(r)=&-4\pi\left(J''-\frac{J'}{r}\right),
\end{align}
which are exactly \eqref{Akernel} and \eqref{Bkernel}. Moreover, for $x=\Ms r/2\ll1$,
\begin{equation}
 \erf x=\frac{2}{\sqrt\pi}\left(x-\frac{x^3}{3}+\frac{x^5}{10}+\cdots\right),
 \qquad \ee^{-x^2}=1-x^2+\frac{x^4}{2}+\cdots .
\end{equation}
Substitution of the above expressions into Eqs.~\eqref{Akernel} and \eqref{Bkernel} gives
\begin{equation}
\mathcal A(r)=\frac{\Ms}{3\sqrt\pi}-\frac{\Ms^3r^2}{60\sqrt\pi}+\order(r^4),
\qquad
\mathcal B(r)=-\frac{\Ms^3r^2}{30\sqrt\pi}+\order(r^4),
\end{equation}
confirming Eqs.~\eqref{Asmall} and \eqref{Bsmall}.  For $x\gg1$, $\erf x\to1$ and the exponential terms are negligible, giving Eqs.~\eqref{Alarge} and \eqref{Blarge}.  Finally, the Fourier representation of the SME tensor potential is
\begin{equation}
U_{\rm NL}^{ij}=4\pi GM\left(\delta^{ij}\calG-2\mathcal I^{ij}\right),
\end{equation}
which proves Eqs.~\eqref{UNLij} and \eqref{bUij}.

\section{Static response in the constrained sector}\label{staticApp}

Here we derive Eq.~\eqref{staticEquation}.  Let
\begin{align}
L_{\mu\nu}\equiv{}&(\D_\mu B_\nu)^{(1)}=\partial_\mu\beta_\nu-\frac12\left(\partial_\mu h_{\nu\lambda}+\partial_\nu h_{\mu\lambda}-\partial_\lambda h_{\mu\nu}\right)b^\lambda,\nonumber\\
L\equiv{}&\eta^{\mu\nu}L_{\mu\nu},\qquad
j_\nu\equiv\partial^\alpha\beta_{\alpha\nu} ,
\label{Ldef}
\end{align}
so that $L_{\mu\nu}-L_{\nu\mu}=\beta_{\mu\nu}$ and $b^\nu L_{\mu\nu}=\frac12\partial_\mu\delta X^{(1)}$.  The Ricci identity gives $b^\sigma R^{(1)}_{\sigma\nu}=\partial^\alpha L_{\nu\alpha}-\partial_\nu L$, and the tensor \eqref{Clinear} can be written as
\begin{equation}
\mathcal C^{(1)}_{\mu\nu}=-b_\mu\Big(b^\sigma R^{(1)}_{\sigma\nu}+\frac12j_\nu\Big)-b_\nu\Big(b^\sigma R^{(1)}_{\sigma\mu}+\frac12j_\mu\Big)+(b\cdot\partial)L_{(\mu\nu)}-\eta_{\mu\nu}(b\cdot\partial)L .
\label{Cexplicit}
\end{equation}
Since $a(\Box)$ has no zeros, in the constrained sector Eq.~\eqref{linearVector} is equivalent to $j_\nu-2\Lambda b_\nu+(\xi/\kappaG)\,b^\sigma R^{(1)}_{\sigma\nu}=0$, to be supplemented by $\delta X^{(1)}=0$.  Using it to eliminate $b^\sigma R^{(1)}_{\sigma\nu}$ from Eq.~\eqref{Cexplicit}, Eq.~\eqref{linearMetric} becomes
\begin{equation}
a(\Box)\left[G^{(1)}_{\mu\nu}+2\kappaG\Lambda\,b_\mu b_\nu-\Big(\kappaG-\frac{\xi}{2}\Big)\left(b_\mu j_\nu+b_\nu j_\mu\right)-\xi(b\cdot\partial)\left(L_{(\mu\nu)}-\eta_{\mu\nu}L\right)\right]=\kappaG T^{\rm m}_{\mu\nu} .
\label{reducedMetric}
\end{equation}
Consider now static fields, a static pressureless source, $T^{\rm m}_{00}=\rho$, and $b^\mu=(0,\bm b)$.  Then $R^{(1)}_{00}=-\frac12\nabla^2h_{00}$ and $L_{00}=\frac12(\bm b\cdot\nabla)h_{00}$.  The constraint gives $b^\nu L_{\mu\nu}=0$, hence $b^\sigma b^\nu R^{(1)}_{\sigma\nu}=-b\cdot j-(\bm b\cdot\nabla)L$, and the vector equation contracted with $b^\nu$ becomes $\xi(\bm b\cdot\nabla)L=(\kappaG-\xi)\,b\cdot j-2\kappaG\Lambda b^2$.  Adding to the time-time component of Eq.~\eqref{reducedMetric} one half of its trace, which eliminates $R^{(1)}$, and using the last relation, we find
\begin{equation}
a(\nabla^2)\left\{\left[\nabla^2+\xi(\bm b\cdot\nabla)^2\right]h_{00}+\kappaG\,b\cdot j\right\}=-\kappaG\rho .
\label{staticWithJ}
\end{equation}
For $\bm b\cdot\bm k\neq0$ and in the absence of an independent vector excitation, the linear system has a unique solution up to gauge transformations.  It has $\beta_{\mu\nu}=0$, i.e.\ $\beta_\mu$ is the gradient of Eq.~\eqref{betaShift}: with $j_\nu=0$, the contraction of Eq.~\eqref{reducedMetric} with $b^\mu$ shows that $b^\sigma R^{(1)}_{\sigma\nu}$ is proportional to $b_\nu$, so that the vector equation only determines the multiplier, $\lambda=\xi R^{(1)}/(4\kappaG)$.  Equation \eqref{staticWithJ} then reduces to Eq.~\eqref{staticEquation}.  The gradient $\partial_\mu\varphi$ involves the inverse of $\bm b\cdot\nabla$, i.e.\ the axial singularity $(b\cdot k)^{-1}$ of Eq.~\eqref{bumblebeeGreenSmooth}.  It drops out of $h_{00}$, but its global definition requires boundary conditions along $\bm b$, which we do not analyze here.

\end{document}